\documentclass[aps,prd,10pt,twocolumn,superscriptaddress,nofootinbib,floatfix,showkeys,amsmath,amssymb]{revtex4-2}
\usepackage{bm,booktabs,graphicx}
\usepackage[hidelinks]{hyperref}
\usepackage{orcidlink}
\newcommand{\jh}{\hat{\bm j}}
\newcommand{\nh}{\hat{\bm n}}
\newcommand{\efree}{e_{\rm free}}

\begin{document}

\title{Free eccentricity and relativistic periastron advance in hierarchical pulsar triples:
Timing constraints and Newtonian octupole forcing}
\author{Hideyoshi Arakida\,\orcidlink{0000-0002-0319-9305}}
\email{arakida.hideyoshi@nihon-u.ac.jp}
\affiliation{College of Engineering, Nihon University, Koriyama, Fukushima 963-8642, Japan}
\date{\today}

\begin{abstract}
Precision timing of hierarchical pulsar triples offers a unique opportunity to investigate three-body dynamics
and test general relativity. We reanalyze publicly available timing data products for PSR J0337+1715 and
investigate the prospects for measuring relativistic periastron advance in PSR J0435+3233. We show that
Newtonian octupole forcing plays a central role in both systems. We derive this forcing for unequal inner
masses and compare orbit-averaged models with direct integrations of the Einstein--Infeld--Hoffmann equations.
In PSR J0337+1715, periodic variations account for most of the previous estimate of the free eccentricity,
$2.6\times10^{-5}$. Using the timing solution of Archibald \textit{et al.}, accounting for correlations with the
strong equivalence principle parameter, and adopting a point-mass reference model, we obtain
$\efree=(5.3\pm0.3_{\rm stat})\times10^{-7}$, about 50 times smaller. The main astrophysical uncertainty comes
from apsidal precession induced by the structure and rotation of the inner white dwarf. We also derive the
condition under which the leading higher-order corrections to the forced eccentricity cancel.
For PSR J0435+3233, forecasts based on orbital elements indicate that both the relativistic advance and the
octupole forcing could reach a nominal $5\sigma$ by 2033 at the current timing precision and cadence.
For the geometry favored by the tertiary mass, omitting the octupole can inflate the inferred relativistic
amplitude by a factor of 2--4. In a noise-free forecast for 2030, the incomplete model gives an apparent
$3.0\sigma$ departure from general relativity even though the octupole signal reaches only $1.7\sigma$.
For this geometry and a fixed observing budget, concentrating observations near the 2036 outer periastron improves
the final octupole measurement, whereas uniform coverage best constrains the relativistic advance.
\end{abstract}

\keywords{pulsars: individual (PSR J0337+1715, PSR J0435+3233) -- binaries: general -- celestial mechanics --
gravitation -- methods: data analysis}
\maketitle

\section{Introduction}

An eccentricity measured at a single epoch in a hierarchical triple contains contributions from several
timescales. The inner eccentricity vector can vary over each orbit, follow the slow precession of the
outer orbit, and precess freely about the forced solution. Distinguishing these contributions matters
both for reconstructing the history of the inner binary and for testing general relativity (GR) with
pulsar timing.

For nearly circular inner orbits, the Newtonian quadrupole and the first post-Newtonian (1PN)
periastron advance both contribute to precession. If the inner masses differ, the Newtonian octupole
can also drive the eccentricity vector at zero eccentricity. In a coplanar system with a fixed outer
orbit, the balance between forcing and precession sets the forced eccentricity [Eq.~\eqref{eq:ef}].
The observational problem depends on how much of the outer orbit the timing data cover.
We examine two pulsar triples that illustrate the distinction.

In PSR J0337+1715, a millisecond pulsar orbits one white dwarf while a second white dwarf
orbits the inner binary \cite{Ransom2014}. The system has provided a stringent test of the
universality of free fall for strongly self-gravitating bodies \cite{Archibald2018,Voisin2020}.
A planet orbiting the triple has been proposed to explain its long-term timing variations
\cite{Voisin2025}. The quadrupole contribution to the inner precession rate is about 2.5 times
the 1PN contribution. Yet \citet{Rafikov2014} found that the inner apsidal line advances at only
about 24\% of the isolated GR rate. The distinction between the precession of a free mode and
the motion of the total eccentricity vector is central to this result.

Using the osculating timing elements, \citet{Rafikov2014} inferred a free eccentricity of
$2.6\times10^{-5}$ and used it to constrain the formation of the system.
\citet{LuanGoldreich2014} used the amplitude of the weaker secular mode to place a lower
bound on the tidal quality factor of the inner white dwarf. We ask how much of that amplitude
remains after removing periodic perturbations, and how the answer depends on the timing
solution and white-dwarf properties. To answer this question, we reanalyze the public timing data products of
\citet{Archibald2018}, which allow us to recover the full parameter covariance.

PSR J0435+3233, discovered with FAST \cite{Yang2026,Freire2026}, contains an 8-day
pulsar--white-dwarf binary and a main-sequence star on a 74-year orbit with $e_2\simeq0.6$.
Timing permits two solutions with mutual inclinations near $85^\circ$ (A) and $54^\circ$ (B).
\citet{Wang2026} compared the effective temperature and luminosity of the tertiary, derived from multiband
photometry, low-resolution spectroscopy and the Gaia DR3 distance, with stellar evolutionary tracks and obtained
$m_3\simeq1.10$--$1.15\,M_\odot$, which favors solution B ($m_3=1.13\pm0.07\,M_\odot$).
\citet{Gopakumar2026} propagated both solutions with a singly averaged model and proposed
distinguishing them through timing, spectroscopy, and astrometry. Here the observations
cover only part of the outer orbit. We ask when timing can separate octupole forcing from
the 1PN advance and how much omitting the octupole biases the inferred advance.

Section~\ref{sec:data} describes the pulsar systems, the published timing solutions, and the public data products
that we reanalyze. Section~\ref{sec:models} presents the dynamical models and tests the averaged models against direct
integrations, including the three-body 1PN interactions discussed by \citet{Arakida2026}. Section~\ref{sec:oct} derives
the low-eccentricity forcing, the secular modes, and the corrections to Laplace--Lagrange theory.
Section~\ref{sec:j0337} reanalyzes the free eccentricity of PSR J0337+1715, and Sec.~\ref{sec:forecast} presents the
timing forecasts for PSR J0435+3233. Section~\ref{sec:disc} discusses the astrophysical and observational implications,
including prospects for timing and astrometry (Sec.~\ref{sec:future}). We summarize our results in Sec.~\ref{sec:concl}.

\section{Pulsar systems and observational data}\label{sec:data}

This work uses published timing solutions and publicly released timing data products. We present no new observations and do
not refit the timing model to the pulse times of arrival (TOAs). For PSR J0337+1715, the public release contains the
derivatives of the timing model at every TOA. We can therefore recover the joint covariance of the fitted parameters and
reanalyze the free eccentricity with its correlations included. For PSR J0435+3233, only marginal parameter uncertainties are
available, and we use them to construct forecasts. Table~\ref{tab:data} summarizes the data products and their use.

\begin{table*}[!htbp]
\centering\small
\caption{Published timing solutions and data products used in this work.}
\label{tab:data}
\resizebox{\textwidth}{!}{%
\begin{tabular}{lllll}
\toprule
System & Source & Data product & Data span & Use in this work\\
\midrule
J0337+1715 & \citet{Ransom2014} (R14) & orbital elements & --- & periodic contributions; comparison (Secs.~\ref{sec:periodic}, \ref{sec:fit})\\
 & \citet{Archibald2018} (A18) & tabulated elements & 5.2 yr & comparison\\
 & \citet{Archibald2018code} & primary-fit elements, $\hat\Delta$ & 5.2 yr & adopted solution (Secs.~\ref{sec:sep}, \ref{sec:cov})\\
 & \citet{Archibald2018data} & residuals, uncertainties, and 40 derivatives for 27\,110 TOAs & MJD 55957--57867 & adopted covariance (Sec.~\ref{sec:cov})\\
 & \citet{Archibald2018code} & 21\,009 TOAs with uncertainties & MJD 55957--56878 & independent reconstruction (Appendix~\ref{app:cov})\\
 & \citet{Voisin2020} & orbital elements at MJD~56492 & 6.2 yr & independent check (Sec.~\ref{sec:compare})\\
\midrule
J0435+3233 & \citet{Yang2026} & solutions A and B, marginal uncertainties & MJD 59101--60877 & reference orbits, noise level, priors (Sec.~\ref{sec:forecast})\\
 & \citet{Freire2026} & number of TOAs and rms residual & 4.9 yr & check of the noise level (Sec.~\ref{sec:obs})\\
 & \citet{Wang2026} & tertiary mass & --- & optional mass prior (case F4, Sec.~\ref{sec:forecast})\\
\bottomrule
\end{tabular}}
\end{table*}

\subsection{Observational properties}
\paragraph{PSR J0337+1715.} The 2.73-ms pulsar orbits a $0.20\,M_\odot$ white dwarf every 1.63~d, and a second white
dwarf of $0.41\,M_\odot$ orbits this pair every 327~d \cite{Ransom2014}. Both orbits are nearly circular
($e_1\simeq6.9\times10^{-4}$, $e_2\simeq0.035$) and coplanar to $1.4\times10^{-3}$~deg. The TOAs in the public data record
span nearly six outer orbits, so the timing data sample the periodic response to the tertiary repeatedly.
The secular modes, with periods of about 850 and 15\,000~yr, must instead be inferred from the dynamics.

\paragraph{PSR J0435+3233.} The pulsar and a white dwarf form an 8.0-d binary with $e_1\simeq1.6\times10^{-4}$ and a
projected semimajor axis $x=7.98$~lt-s. A main-sequence star orbits the pair with $P_2\simeq74$~yr and
$e_2\simeq0.6$ \cite{Yang2026,Freire2026}. The published 4.9-yr data span covers about 7\% of the outer orbit, and the next outer
periastron passage occurs in 2036.

\paragraph{Comparison systems.} We also consider PSR J1618$-$3921, a 22.7-d binary with a proposed
tertiary on a wide, highly eccentric orbit \cite{Octau2018,Grunthal2024,Shukla2025}, and PSR B1620$-$26, a 191-d
pulsar--white-dwarf binary with a planetary tertiary \cite{Thorsett1999,Sigurdsson2003,SigurdssonThorsett2005}.
We use them only to test the averaged models (Sec.~\ref{sec:acc}).

\subsection{Published timing solutions}
\citet{Ransom2014} published the first timing solution of PSR J0337+1715. \citet{Archibald2018} fitted 5.2~yr of Arecibo,
GBT, and WSRT data with a 1PN three-body model at the reference epoch MJD~55920. Their model includes the parameter
$\Delta$, the fractional difference between the gravitational and inertial masses of the pulsar, which tests the strong
equivalence principle (SEP). We distinguish the elements tabulated in that paper from those of the primary
fit in the accompanying public analysis \cite{Archibald2018code}, which retains the fitted value $\hat\Delta$. We adopt the
primary fit. \citet{Voisin2020} independently fitted 6.2~yr of Nan\c{c}ay data at MJD~56492.

For PSR J0435+3233 we use the solution of \citet{Yang2026}, based on 192 FAST sessions between MJD~59101 and 60877
together with $\gamma$-ray timing and Gaia astrometry. It permits two orbital geometries, A and B, with different masses
and mutual inclinations. \citet{Freire2026} analyzed 997 TOAs over 4.9~yr with an rms residual of $1.49~\mu$s.

\subsection{Publicly available timing data}
Two public releases accompany the analysis of \citet{Archibald2018}. The data record \cite{Archibald2018data} lists, for
each of 27\,110 TOAs, the timing residual, its uncertainty, and the derivatives of the timing model with respect to all 40
fitted parameters. These include 15 orbital parameters, the parametrized post-Newtonian (PPN) deviations $\delta\gamma$ and
$\delta\beta$, and parameters for spin, astrometry, dispersion, profile evolution, and jumps. The code
release \cite{Archibald2018code} contains the timing code, 21\,009 TOAs with their uncertainties, and the
notebooks that give the primary fit. The adopted central values come from the primary fit and the adopted covariance from the
data record. We use the TOAs of the code release only in an independent reconstruction of that covariance
(Appendix~\ref{app:cov}).

\subsection{Parameter covariance and uncertainties}\label{sec:datacov}
The uncertainties tabulated by \citet{Archibald2018} do not specify the parameter correlations, which control the error of
the small free eccentricity. We recover them from the data record. With the matrix $\mathsf D$ of the published
derivatives and the weights $\mathsf W={\rm diag}(\sigma_k^{-2})$ given by the TOA uncertainties $\sigma_k$, the covariance of
the linearized timing model is
\begin{equation}
  \mathsf C=(\mathsf D^{\rm T}\mathsf W\mathsf D)^{-1}.
  \label{eq:covdata}
\end{equation}
The standard errors from Eq.~\eqref{eq:covdata} are between 0.98 and 1.01 times the published derivative-refit values for all orbital
and PPN parameters. Appendix~\ref{app:cov} describes this comparison and the independent reconstruction in detail.
We use no covariance for the solution of \citet{Ransom2014}. For those of \citet{Voisin2020} and \citet{Yang2026}, only
marginal errors are available. For PSR J0435+3233 we therefore approximate the prior covariance by a diagonal matrix
and test the effect of possible correlations in Sec.~\ref{sec:fisher}.

\subsection{Orbital configurations}\label{sec:config}
Table~\ref{tab:ic} lists the adopted parameters. We use the timing components of the eccentricity vector,
$(\epsilon_1,\epsilon_2)=(e\sin\omega,e\cos\omega)$. For PSR J0337+1715 we assume coplanar orbits. For PSR J0435+3233 the two
solutions have mutual inclinations near $85^\circ$ (A) and $54^\circ$ (B). For the comparison systems, the orientation and the outer
orbital phase are not known, and we assume representative values. Appendix~\ref{app:ic} explains how we convert the
parameters to initial conditions.

\begin{table*}[!htbp]
\centering\footnotesize
\caption{Adopted parameters (epoch MJD). Inner orbit: pulsar about the inner barycenter; outer orbit: inner barycenter
about the system barycenter. For PSR J0435+3233 the outer elements are those of the barycentric orbit of the inner binary
($\omega_2$ of the timing convention); for PSR J0337+1715 (A18) the published table values and the primary fit of the public analysis
\cite{Archibald2018code}, which carries the fitted SEP parameter $\hat\Delta$ and is used for the adopted result
(Sec.~\ref{sec:sep}); for PSR J1618$-$3921 and PSR B1620$-$26 the orientation ($\omega_1=40^\circ$,
$\omega_2=60^\circ$, mutual inclination $5^\circ$--$100^\circ$) and the outer phase (periastron at mid-window) are assumed.}
\label{tab:ic}
\begin{tabular*}{\textwidth}{@{\extracolsep{\fill}}lccc@{}}
\toprule
 & J0337+1715 (R14) & J0337+1715 (A18, table) & J0337+1715 (A18, primary fit)\\
\midrule
epoch & 55920.0 & 55920.0 & 55920.0\\
$m_{\rm p}$, $m_{\rm c}$, $m_3$ ($M_\odot$) & 1.4378, 0.19751, 0.4101 & 1.4359, 0.19730, 0.40962 & 1.43594, 0.197306, 0.409626\\
$P_1$ (d) & 1.629401788 & 1.6293932 & 1.62939341669\\
$(\epsilon_1,\epsilon_2)_1$ & $(6.8567, -0.9171)\times10^{-4}$ & $(6.8833, -0.91401)\times10^{-4}$ & $(6.88262, -0.913954)\times10^{-4}$\\
$t_{\rm asc,1}$ & 55920.407717436 & 55920.40771662 & 55920.40771664137\\
$P_2$ & 327.257541 d & 327.25685 d & 327.256885572 d\\
$(\epsilon_1,\epsilon_2)_2$ or $e_2$, $\omega_2$ & $(3.5186, -0.3462)\times10^{-2}$ & $(3.5186, -0.3463)\times10^{-2}$ & $(3.518597, -0.346307)\times10^{-2}$\\
$t_{\rm asc,2}$ or $T_{0,2}$ & 56233.935815 & 56233.93512 & 56233.935160\\
$i_1$, $i_2$, $\Omega_1$, $\Omega_2$ (deg) & coplanar & coplanar & coplanar ($\hat\Delta=-1.085\times10^{-6}$)\\
references & \cite{Ransom2014} & \cite{Archibald2018} & \cite{Archibald2018code}\\
\bottomrule
\end{tabular*}

\medskip
\begin{tabular*}{\textwidth}{@{\extracolsep{\fill}}lcccc@{}}
\toprule
 & J0435+3233 A & J0435+3233 B & J1618$-$3921 & B1620$-$26\\
\midrule
epoch & 59997.5 & 59997.5 & --- & ---\\
$m_{\rm p}$, $m_{\rm c}$, $m_3$ ($M_\odot$) & 1.16, 0.273, 0.91 & 1.34, 0.305, 1.13 & 1.20, 0.20, 0.6 & 1.35, 0.34, 0.0024\\
$P_1$ (d) & 7.9981682063 & 7.9981682063 & 22.7455991 & 191.44281\\
$(\epsilon_1,\epsilon_2)_1$ & $(1.39437, -0.84127)\times10^{-4}$ & $(1.39437, -0.84127)\times10^{-4}$ & $e_1=0.02741$ & $e_1=0.02532$\\
$t_{\rm asc,1}$ & 59997.477140343 & 59997.477140343 & --- & ---\\
$P_2$ & 26850 d & 26872 d & 300 yr & 68 yr\\
$(\epsilon_1,\epsilon_2)_2$ or $e_2$, $\omega_2$ & 0.59822, $31.87^\circ$ & 0.59825, $31.81^\circ$ & 0.93 & 0.13\\
$t_{\rm asc,2}$ or $T_{0,2}$ & 64802.8 & 64803.5 & --- & ---\\
$i_1$, $i_2$, $\Omega_1$, $\Omega_2$ (deg) & 107.7, 146.3, 105, 213 & 111.0, 150.0, 264, 212 & assumed & assumed\\
references & \cite{Yang2026} & \cite{Yang2026} & \cite{Grunthal2024,Shukla2025} & \cite{Thorsett1999,Sigurdsson2003}\\
\bottomrule
\end{tabular*}
\end{table*}

\section{Dynamical models and numerical methods}\label{sec:models}

\subsection{Jacobi coordinates and orbital elements}
Let $m_1$ and $m_2$ denote the pulsar and inner companion masses, respectively, and $m_3$ the
tertiary mass. With $m=m_1+m_2$ and $\mu_1=m_1m_2/m$, we use the Jacobi vectors
$\bm r_1=\bm x_1-\bm x_2$ and $\bm r_2=\bm x_3-(m_1\bm x_1+m_2\bm x_2)/m$.
The unit vector $\nh=\bm r_2/r_2$ points toward the tertiary. We describe the inner orbit by
its eccentricity vector $\bm e_1$ and dimensionless angular momentum
$\bm j_1=(1-e_1^2)^{1/2}\jh$.

The timing convention reverses the direction of the outer relative orbit. Timing tracks the
pulsar about the inner barycenter and that barycenter about the system barycenter.
The corresponding eccentricity vectors are $\bm e_1$ and $-\bm e_2$.
In addition to the timing components $(\epsilon_1,\epsilon_2)$ of Sec.~\ref{sec:config}, we use the complex
eccentricity $z=e\,{\rm e}^{{\rm i}\varpi}=\epsilon_2+{\rm i}\epsilon_1$ for coplanar orbits.

\subsection{Single- and doubly averaged Hamiltonians}
The inner vectors obey the Milankovitch equations \cite{Tremaine2023}
\begin{equation}
  \begin{gathered}
  \frac{d\bm e_1}{dt}=-\frac{1}{L_1}\Bigl(\bm j_1\times\frac{\partial\mathcal K}{\partial\bm e_1}
  +\bm e_1\times\frac{\partial\mathcal K}{\partial\bm j_1}\Bigr),\\
  \frac{d\bm j_1}{dt}=-\frac{1}{L_1}\Bigl(\bm j_1\times\frac{\partial\mathcal K}{\partial\bm j_1}
  +\bm e_1\times\frac{\partial\mathcal K}{\partial\bm e_1}\Bigr),
  \end{gathered}
  \label{eq:milank}
\end{equation}
with $L_1=\mu_1(Gma_1)^{1/2}$. Averaging the Newtonian multipole series over the inner orbit with $\bm r_2$ held fixed
gives the single-averaged (SA) Hamiltonian $\mathcal K=\sum_{l\ge2}\mathcal K_l$,
\begin{equation}
  \begin{gathered}
  \mathcal K_l=-\frac{G\mu_1m_3}{r_2^{l+1}}\,\mathcal M_l\,
  \bigl\langle r_1^lP_l(\hat{\bm r}_1\!\cdot\!\nh)\bigr\rangle,\\
  \mathcal M_l=\frac{m_2^{l-1}-(-m_1)^{l-1}}{m^{l-1}} ,
  \end{gathered}
  \label{eq:Kl}
\end{equation}
where the quadrupole and octupole terms in Eq.~\eqref{eq:Kl} are
\begin{align}
  \mathcal K_{\rm Q}&=\frac{G\mu_1m_3a_1^2}{4r_2^3}
    \bigl[-1+6e_1^2+3(\bm j_1\!\cdot\!\nh)^2\nonumber\\
    &\qquad-15(\bm e_1\!\cdot\!\nh)^2\bigr],\label{eq:KQ}\\
  \mathcal K_{\rm O}&=\frac{5G\mu_1m_3\,d\,a_1^3}{16r_2^4}(\bm e_1\!\cdot\!\nh)
    \bigl[-3+24e_1^2-35(\bm e_1\!\cdot\!\nh)^2\nonumber\\
    &\qquad+15(\bm j_1\!\cdot\!\nh)^2\bigr],\qquad d=\frac{m_1-m_2}{m}.
    \label{eq:KO}
\end{align}
The inner 1PN advance is added as $\kappa\,\dot\omega_{\rm 1PN}\,\jh\times\bm e_1$ with
$\dot\omega_{\rm 1PN}=3(Gm)^{3/2}/[c^2a_1^{5/2}(1-e_1^2)]$ ($\kappa=1$ in GR), and the octupole term is multiplied by
an amplitude $\lambda$ ($\lambda=1$ in Newtonian gravity).

The SA model retains the outer phase. We prescribe $\bm r_2(t)$ either from a fixed
Keplerian orbit or from a direct integration. Averaging $\mathcal K$ over the outer
Keplerian orbit gives the doubly averaged (DA) model. We use Q for quadrupole order
and QO for quadrupole plus octupole order, as in SA-Q and SA-QO.
For coplanar orbits, linearizing the DA equations gives the Laplace--Lagrange (LL)
system (Sec.~\ref{sec:LL}). In Sec.~\ref{sec:origin} we also evaluate the DA
Hamiltonian through $l=8$ by numerical quadrature over both mean anomalies.

\subsection{Direct integrations}
We integrate four models from the same osculating Jacobi state. The Newtonian model (N)
provides the reference trajectory. Model N+1 adds the inner two-body 1PN acceleration.
Model N+1+2 also includes the two-body 1PN interaction between the inner barycenter
(mass $m$) and the tertiary. We apply the barycenter acceleration equally to the two inner
bodies and the corresponding outer acceleration to the tertiary. The fourth model uses the full
Einstein--Infeld--Hoffmann (EIH) equations in harmonic gauge \cite{EIH1938}. For this choice of two-body
terms, EIH$-$(N+1+2) defines the three-body 1PN residual.

We use the eighth-order Runge--Kutta integrator DOP853 \cite{Hairer1993} with relative tolerances of
$10^{-12}$--$10^{-13}$. Both N+1 and EIH reproduce the isolated inner 1PN advance to
$10^{-5}$, and N+1+2 reproduces the outer advance to 0.5\%. Differences between the EIH
accelerations and those from the 1PN Lagrangian of \citet{Arakida2026} scale as $c^{-4}$
(Appendix~\ref{app:checks}).

\subsection{Extraction of mean orbital elements}\label{sec:mean}
\begin{figure*}[!htbp]
\centering
\includegraphics[width=0.8\textwidth]{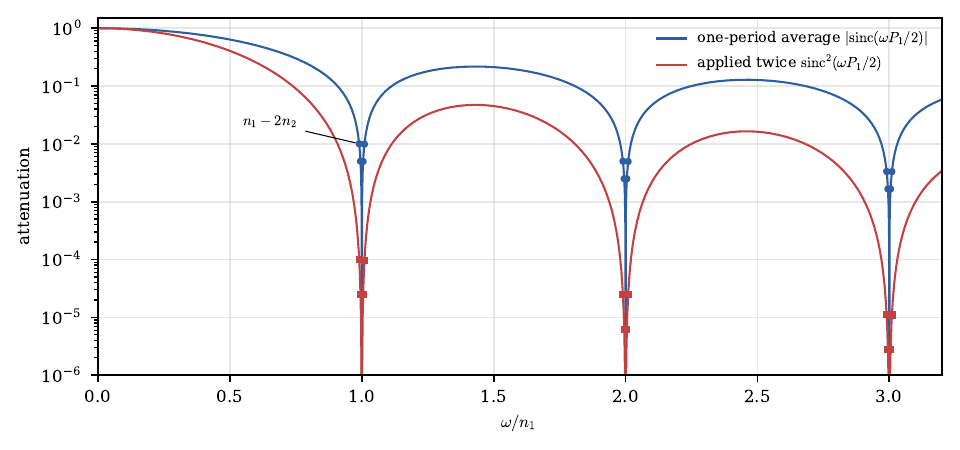}
\caption{Frequency response of the one-period running average (blue) and of its square (red), with the combination
frequencies $kn_1+jn_2$ ($|j|\le2$) of PSR J0337+1715 marked.}
\label{fig:filter}
\end{figure*}

To compare direct integrations with averaged models, we first smooth the Newtonian osculating
vectors $(\bm j_1,\bm e_1)$ over one inner period using the centered running average
\begin{equation}
  \mathcal A_T[f](t)=\frac1T\int_{t-T/2}^{t+T/2}f(t')\,dt',\qquad T=P_1 .
\end{equation}
For a harmonic $f={\rm e}^{{\rm i}\omega t}$, $\mathcal A_T[f]={\rm e}^{{\rm i}\omega t}\,{\rm sinc}(\omega T/2)$ and
$\mathcal A_T^2[f]={\rm e}^{{\rm i}\omega t}\,{\rm sinc}^2(\omega T/2)$, with ${\rm sinc}\,x=\sin x/x$ (Fig.~\ref{fig:filter}).
At a combination frequency $\omega=kn_1+jn_2$,
$|{\rm sinc}[\pi(k+jn_2/n_1)]|\simeq|jn_2/(kn_1)|$: a single average suppresses such terms only by
$\mathcal O(n_2/n_1)$, the twofold average by $\mathcal O(n_2^2/n_1^2)$. For PSR J0337+1715 the term at $n_1-2n_2$
($2n_2/n_1\simeq0.01$) leaks with $1.9\times10^{-7}$ through a single average; applying the running average twice
suppresses this residual by an additional factor of approximately $2n_2/n_1$, to $\sim2\times10^{-9}$. We therefore use
the twofold running average (a triangular window of width $2P_1$), with the time stamp at the exact window center (half a sample off produces an apparent error of
$9\times10^{-8}$~lt-s in $x$ of PSR J0435+3233). To avoid confusion with the
doubly averaged \emph{dynamics} (DA), we call the second average over one outer period the \emph{outer-period mean}; it
is likewise applied twice where needed.
Each SA or DA solution is passed through the same filter, and its initial state is iterated until the filtered SA
solution matches the filtered direct one at the first output time; this removes the curvature bias of the window.

The inner-orbit mean of the Newtonian osculating elements depends on whether the 1PN acceleration acts within the
averaging window: starting from the same state, N+1 and N give mean eccentricity vectors that differ by
$|\Delta\bm e_1|\simeq3Gm/(c^2a_1)$ ($5.0\times10^{-7}$ for PSR J0435+3233, $1.5\times10^{-6}$ for PSR J0337+1715).
This is a difference in the definition of mean elements, absorbed by fitted initial elements; we therefore start each
SA or DA run from the mean of the direct run with which it is compared and quote differences relative to $t_0$.

\subsection{Accuracy of orbital averaging over an observing span}\label{sec:acc}

Doubly averaged models describe evolution over many outer periods, whereas timing observations
often cover only a fraction of one period. We compare the averaged models with
direct integrations over the observing span to separate averaging errors from the
effects of omitted relativistic interactions.
\subsubsection{PSR J0435+3233}
\begin{figure*}[!htbp]
\centering
\includegraphics[width=\textwidth]{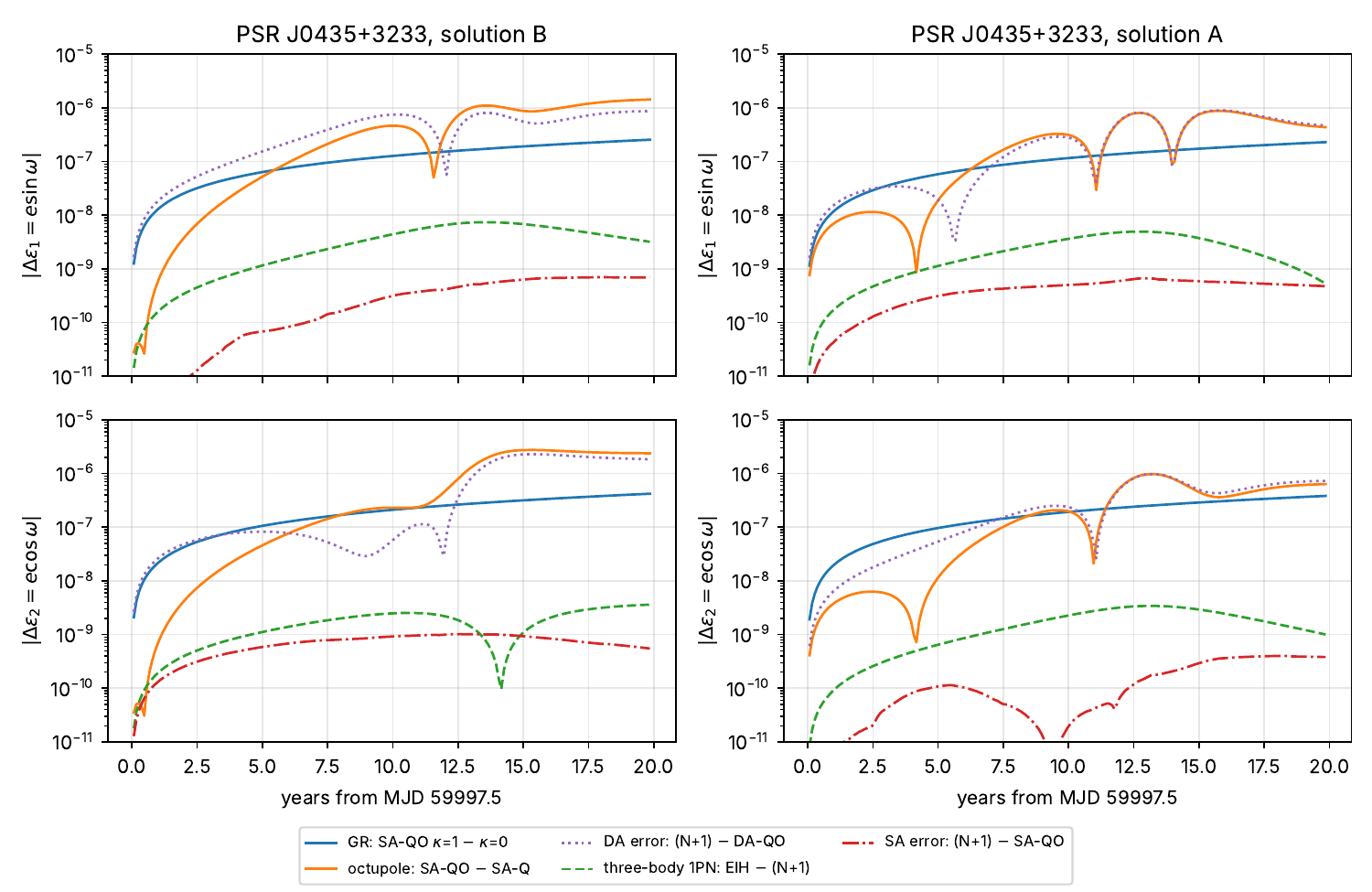}
\caption{PSR J0435+3233: differences between models in $\epsilon_1$ and $\epsilon_2$ (envelope over 0.1-yr bins) for
solutions B (left) and A (right). The EIH$-$(N+1) curve includes the outer two-body
1PN contribution, which is negligible here (Table~\ref{tab:j0435}).}
\label{fig:j0435}
\end{figure*}

For both solutions of \citet{Yang2026}, we follow the system for 20~yr from MJD~59997.5,
across the 2036 outer periastron. Table~\ref{tab:j0435} gives the maximum differences,
and Fig.~\ref{fig:j0435} shows when they occur. After periastron the octupole signal
exceeds the 1PN signal by a factor of 2.5--7. The tidal field during the passage differs
sharply from its orbital average. The DA error then reaches the scale of the octupole signal
in the eccentricity components and $(4$--$6)\times10^{-4}$~lt-s in $x$.

Retaining the outer phase reduces the SA-QO error in each eccentricity component to
at most $1.0\times10^{-9}$ relative to N+1. The difference from EIH reaches
$7\times10^{-9}$, mostly because SA-QO omits three-body 1PN effects.
Relative to N+1, the error in $x$ is $(1.0$--$1.4)\times10^{-8}$~lt-s, about
$1.2\times10^{-5}$ of the quadrupole-driven change and a factor of 15--20 below
the annual FAST uncertainty. It scales as $P_1^{1.3}$ when we vary the inner period.
This residual measures a correction to SA itself. By retaining the outer phase,
SA already includes part of Brown's correction to DA (Sec.~\ref{sec:origin}).

\begin{table*}[!htbp]
\centering
\caption{PSR J0435+3233: maximum over 20~yr of the change of the difference between two models in
$\epsilon_1=e\sin\omega$, $\epsilon_2=e\cos\omega$ and $x$ (only the $\sin i$ variation is included in $x$).}
\label{tab:j0435}
\resizebox{\textwidth}{!}{%
\begin{tabular}{lcccccc}
\toprule
 & \multicolumn{3}{c}{solution B} & \multicolumn{3}{c}{solution A}\\
 & $\Delta\epsilon_1$ & $\Delta\epsilon_2$ & $\Delta x$ (lt-s) & $\Delta\epsilon_1$ & $\Delta\epsilon_2$ & $\Delta x$ (lt-s)\\
\midrule
GR signal: SA-QO, $\kappa=1$ minus $\kappa=0$ & $2.6\times10^{-7}$ & $4.2\times10^{-7}$ & $3\times10^{-12}$ & $2.3\times10^{-7}$ & $3.8\times10^{-7}$ & $2\times10^{-12}$\\
octupole signal: SA-QO minus SA-Q             & $1.4\times10^{-6}$ & $2.8\times10^{-6}$ & $1.0\times10^{-9}$ & $8.8\times10^{-7}$ & $9.8\times10^{-7}$ & $1.8\times10^{-9}$\\
three-body 1PN: EIH minus N+1+2               & $7.4\times10^{-9}$ & $3.6\times10^{-9}$ & $8.2\times10^{-9}$ & $4.9\times10^{-9}$ & $3.4\times10^{-9}$ & $7.5\times10^{-9}$\\
outer two-body 1PN: N+1+2 minus N+1           & $4\times10^{-12}$ & $3\times10^{-12}$ & $9\times10^{-12}$ & $4\times10^{-12}$ & $1.4\times10^{-11}$ & $7\times10^{-12}$\\
SA error: N+1 minus SA-QO ($\kappa=1$)        & $7.0\times10^{-10}$ & $1.0\times10^{-9}$ & $1.0\times10^{-8}$ & $6.7\times10^{-10}$ & $4.0\times10^{-10}$ & $1.4\times10^{-8}$\\
SA error: EIH minus SA-QO ($\kappa=1$)        & $6.9\times10^{-9}$ & $4.2\times10^{-9}$ & $1.3\times10^{-8}$ & $4.3\times10^{-9}$ & $3.3\times10^{-9}$ & $1.9\times10^{-8}$\\
SA error, Newtonian: N minus SA-QO ($\kappa=0$) & $6.8\times10^{-10}$ & $1.0\times10^{-9}$ & $1.0\times10^{-8}$ & $6.7\times10^{-10}$ & $4.0\times10^{-10}$ & $1.4\times10^{-8}$\\
DA error: N+1 minus DA-QO ($\kappa=1$)        & $8.7\times10^{-7}$ & $2.3\times10^{-6}$ & $6.4\times10^{-4}$ & $9.0\times10^{-7}$ & $9.8\times10^{-7}$ & $3.8\times10^{-4}$\\
\bottomrule
\end{tabular}}
\end{table*}

\subsubsection{PSR J0337+1715}
Here $P_1/P_2=5.0\times10^{-3}$ and $a_1/a_2=0.027$. Over 10~yr from MJD~55920 the GR signal in $z_1$ is
$1.45\times10^{-5}$. SA-QO driven by the outer Jacobi vector of the direct run follows the direct mean to
$2.8\times10^{-8}$ (N and N+1) and $0.9\times10^{-8}$ (EIH); with a fixed Keplerian outer orbit the error is
$3.2\times10^{-7}$, because the outer apse advances by $0.0235$~deg\,yr$^{-1}$. These differences exceed the formal
uncertainties of the timing elements, which is why the timing of this system requires direct integration; the SA and
LL models serve the interpretation of its secular modes.

\subsubsection{\texorpdfstring{PSR J1618$-$3921 and PSR B1620$-$26}{PSR J1618-3921 and PSR B1620-26}}
We placed the outer periastron in the middle of a 20-yr window and used mutual inclinations of $5^\circ$, $40^\circ$ and
$100^\circ$ for J1618$-$3921 (the near-coplanar and near-perpendicular cases considered by \citet{Shukla2025}), and
$5^\circ$ and $40^\circ$ for B1620$-$26 (Table~\ref{tab:comp}). In PSR J1618$-$3921 ($e_2=0.93$) the SA error is 2--6
percent of the GR signal and grows as $P_1^{1.7}$. It depends steeply on the unknown outer period (for $40^\circ$:
$2.7\times10^{-6}$, $3.7\times10^{-7}$ and $6.4\times10^{-8}$, i.e.\ 21, 2.9 and 0.5 percent of the GR signal, for
$P_2=150$, 300 and 600~yr) and on the outer phase: with the periastron outside the window (2--10~yr before or after it) the SA error drops to
$\approx1\times10^{-8}$ (0.1 percent of the GR signal) and the octupole signal to $10^{-7}$--$4\times10^{-6}$, whereas a
periastron inside the window gives $(2.5$--$3.7)\times10^{-7}$. A GR test in this system therefore requires higher-order SA corrections or
direct integration near periastron. In PSR B1620$-$26 the GR and octupole signals are comparable and SA is accurate to
$3\times10^{-9}$.

\begin{table*}[!htbp]
\centering\small
\caption{Comparison systems: maximum change over 20~yr of the inner eccentricity vector, $|\Delta\bm e_1|$, outer
periastron at mid-window; mutual inclinations $5^\circ$ / $40^\circ$ / $100^\circ$ (J1618$-$3921) and $5^\circ$ / $40^\circ$
(B1620$-$26).}
\label{tab:comp}
\resizebox{\textwidth}{!}{%
\begin{tabular}{lcc}
\toprule
 & J1618$-$3921 & B1620$-$26\\
\midrule
octupole signal (SA-QO minus SA-Q) & $1.1\times10^{-4}$ / $5.5\times10^{-5}$ / $5.3\times10^{-5}$ & $5.3\times10^{-7}$ / $2.4\times10^{-7}$\\
GR signal                          & $1.3\times10^{-5}$ (all) & $3.7\times10^{-7}$ (both)\\
three-body 1PN (EIH minus N+1)     & $6.1\times10^{-9}$ (all) & $6\times10^{-12}$ / $5\times10^{-12}$\\
SA error (N+1 minus SA-QO)         & $7.4\times10^{-7}$ / $3.7\times10^{-7}$ / $2.2\times10^{-7}$ & $2.8\times10^{-9}$ / $1.6\times10^{-9}$\\
DA error (N+1 minus DA-QO)         & $3.4\times10^{-4}$ / $2.6\times10^{-4}$ / $3.2\times10^{-4}$ & $1.7\times10^{-6}$ / $1.1\times10^{-6}$\\
\bottomrule
\end{tabular}}
\end{table*}

\subsubsection{Higher-order Newtonian and three-body 1PN effects}
The decomposition N+1 $\to$ N+1+2 $\to$ EIH (Table~\ref{tab:j0435}) shows that the outer two-body 1PN term changes the
inner elements of PSR J0435+3233 by $\lesssim10^{-11}$ and of PSR J0337+1715 by $1.5\times10^{-10}$ in 10~yr, so that
practically all of EIH$-$(N+1) is the three-body residual EIH$-$(N+1+2): $\lesssim7\times10^{-9}$ in $\epsilon_{1,2}$ for
J0435+3233 (1/35--1/120 of the two-body 1PN signal in the same components over 20~yr) and $2.8\times10^{-8}$ for J0337+1715 (1/500 of the GR signal over
10~yr). This residual depends on how the two-body contributions are defined.
A comparison with individual secular 1PN cross terms \cite{Arakida2026,Will2026}
requires consistent definitions of the orbital elements and the averaging procedure.
The residual is negligible for the present precision of PSR J0435+3233 over the baselines
considered, but for PSR J0337+1715 it exceeds the formal errors of the timing elements and must be retained in timing
models of that system. The higher Newtonian multipoles enter the secular frequencies of PSR J0337+1715 at the
$10^{-3}$ level (Sec.~\ref{sec:origin}).

\section{Octupole forcing and secular eccentricity modes}\label{sec:oct}

We first derive the octupole forcing of a nearly circular inner orbit and the resulting forced eccentricity. We then
introduce the secular modes and the higher-order corrections needed to interpret PSR J0337+1715.
The key distinction at small $e_1$ is whether a perturbation can excite an initially circular
orbit. The parity of the multipole determines which terms can do so.
\subsection{Multipole parity and the low-eccentricity expansion}
Reversing $\bm e_1$ maps the inner Kepler ellipse onto itself rotated by $\pi$, i.e.\ $\bm r_1\to-\bm r_1$ along the
orbit. Since $P_l(-x)=(-1)^lP_l(x)$, $\mathcal K_l(-\bm e_1)=(-1)^l\mathcal K_l(\bm e_1)$ at fixed $\bm j_1$: for even
$l$ only even powers of $\bm e_1$ occur and for odd $l$ only odd powers. Hence
\begin{equation}
  \begin{gathered}
  \frac{d\bm e_1}{dt}\Big|_{l\ {\rm even}}=\mathcal O(e_1),\\
  \frac{d\bm e_1}{dt}\Big|_{l\ {\rm odd}}=\mathcal O(1)+\mathcal O(e_1^2),\\
  \frac{d\bm e_1}{dt}\Big|_{\rm 1PN}=\kappa\,\dot\omega_{\rm 1PN}\,\jh\times\bm e_1 .
  \end{gathered}
\end{equation}
Parity alone permits, but does not guarantee, the $\mathcal O(1)$ term for odd $l$; its coefficient must be computed.
For $l=3$, to first order in $e_1$,
$\mathcal K_{\rm O}=\frac{15}{16}G\mu_1m_3\,d\,a_1^3r_2^{-4}(\bm e_1\!\cdot\!\nh)[5(\jh\!\cdot\!\nh)^2-1]+\mathcal O(e_1^3)$,
and Eq.~\eqref{eq:milank} gives the octupole forcing
\begin{equation}
  \bm f_{\rm oct}=\frac{15}{16}\,n_1\,\frac{m_3}{m}\,d\,\Bigl(\frac{a_1}{r_2}\Bigr)^4
  \bigl[1-5(\jh\!\cdot\!\nh)^2\bigr]\,\jh\times\nh ,
  \label{eq:foct}
\end{equation}
with $n_1=(Gm/a_1^3)^{1/2}$ and a relative correction $\mathcal O(e_1^2)$. It lies in the inner orbital plane,
perpendicular to the projection of $\nh$, and vanishes for $m_1=m_2$, for $(\jh\!\cdot\!\nh)^2=1/5$ and for
$\jh\parallel\nh$. For $l=5$, $\mathcal M_5=-d\,(m_1^2+m_2^2)/m^2$ and
\begin{equation}
  \begin{split}
  \bm f_{5}={}&\frac{105}{128}\,n_1\,\frac{m_3}{m}\,d\,\frac{m_1^2+m_2^2}{m^2}\Bigl(\frac{a_1}{r_2}\Bigr)^6\\
  &\times\bigl[21(\jh\!\cdot\!\nh)^4-14(\jh\!\cdot\!\nh)^2+1\bigr]\,\jh\times\nh .
  \end{split}
\end{equation}
For generic orientations, therefore, odd multipoles force the eccentricity in the circular limit, with $\bm f_5$
smaller than $\bm f_{\rm oct}$ by $\mathcal O[(a_1/r_2)^2]$. To first order in $e_1$ the quadrupole and the 1PN term act
linearly,
\begin{equation}
  \begin{split}
  \frac{d\bm e_1}{dt}&=\mathsf A(t)\,\bm e_1+\lambda\,\bm f_{\rm oct}(t),\\
  \mathsf A\bm e_1&=\Omega_{\rm Q}\bigl[-4\,\jh\times\bm e_1+10(\bm e_1\!\cdot\!\nh)\,\jh\times\nh\\
  &\quad-2(\jh\!\cdot\!\nh)\,\bm e_1\times\nh\bigr]+\kappa\,\dot\omega_{\rm 1PN}\,\jh\times\bm e_1,
  \end{split}
  \label{eq:lin}
\end{equation}
with $\Omega_{\rm Q}=\frac34n_1(m_3/m)(a_1/r_2)^3$. All expressions were verified by exact symbolic averaging and
against the full SA equations (Appendix~\ref{app:checks}).

\subsection{Periodic and secular forcing}
Averaged over the outer Kepler orbit, Eq.~\eqref{eq:foct} becomes, in the basis $(\hat{\bm u}_2,\hat{\bm v}_2,
\hat{\bm z}_2)$ of the outer orbit (periapse, in-plane normal, orbit normal) with $\jh=(j_u,j_v,j_z)$,
\begin{equation}
  \begin{split}
  \langle\bm f_{\rm oct}\rangle_2={}&\frac{15}{16}\,n_1\frac{m_3}{m}\,d\Bigl(\frac{a_1}{a_2}\Bigr)^4
  \frac{e_2}{(1-e_2^2)^{5/2}}\\
  &\times\begin{pmatrix}
  \tfrac52\,j_uj_vj_z\\[2pt]
  -\tfrac14\,j_z(15j_u^2+5j_v^2-4)\\[2pt]
  \tfrac14\,j_v(5j_u^2+5j_v^2-4)
  \end{pmatrix}.
  \end{split}
  \label{eq:fDA}
\end{equation}
The outer-orbit average in Eq.~\eqref{eq:fDA} is proportional to $e_2/(1-e_2^2)^{5/2}$, with an angular dependence determined by the
orientation of the inner orbit; it vanishes for a circular outer orbit. Before averaging, $\bm f_{\rm oct}$ varies with
the outer phase; for a nearly circular and coplanar outer orbit, and for $n_2\gg g_{\rm Q},\dot\omega_{\rm 1PN}$, it rotates
with $\nh$ and the periodic response has the amplitude
\begin{equation}
  \delta e_{\rm per}\simeq\frac{15}{16}\,\frac{n_1}{n_2}\,\frac{m_3}{m}\,d\Bigl(\frac{a_1}{a_2}\Bigr)^4 .
  \label{eq:dper}
\end{equation}
For general mutual inclinations or eccentric outer orbits several harmonics of the outer orbital frequency appear.

\subsection{Free and forced eccentricities}
In the coplanar limit, the combined quadrupole and 1PN terms give
$\langle\mathsf A\rangle_2\bm e_1=(g_{\rm Q}+\kappa\dot\omega_{\rm 1PN})\,\hat{\bm z}_2\times\bm e_1$,
where $g_{\rm Q}=\frac34n_1(m_3/m)(a_1/a_2)^3(1-e_2^2)^{-3/2}$. Holding the outer orbit fixed,
we obtain the stationary solution
\begin{equation}
  \begin{gathered}
  \bm e_{\rm f}=-\frac{\nu}{g_{\rm Q}+\kappa\dot\omega_{\rm 1PN}}\,\hat{\bm u}_2,\\
  \nu=\frac{15}{16}n_1\frac{m_3}{m}d\Bigl(\frac{a_1}{a_2}\Bigr)^4\frac{e_2}{(1-e_2^2)^{5/2}} ,
  \end{gathered}
  \label{eq:ef}
\end{equation}
i.e.\ $e_{\rm f}=\frac54\,d\,(a_1/a_2)\,e_2/(1-e_2^2)$ without the 1PN term. Since $-\hat{\bm u}_2$ is the periastron
direction of the inner binary's timing orbit, the forced eccentricity of the pulsar orbit is aligned with the outer
periastron for $m_1>m_2$. The 1PN advance reduces $e_{\rm f}$ by $g_{\rm Q}/(g_{\rm Q}+\kappa\dot\omega_{\rm 1PN})$. The
general solution of Eq.~\eqref{eq:lin} is the forced response plus a freely precessing (free) part; when the outer
orbit itself precesses the two become the secular eigenmodes of Sec.~\ref{sec:LL}.

\subsection{Conditions for octupole dominance}
Comparing $|\bm f_{\rm oct}|$ with $\Omega_{\rm Q}e_1$ and $\dot\omega_{\rm 1PN}e_1$ at the outer separation $r_2$
(angular factor set to unity; its maximum is 1.38) defines
\begin{equation}
  \begin{gathered}
  e_{\rm crit,Q}(r_2)=\frac54\,|d|\,\frac{a_1}{r_2},\\
  e_{\rm crit,GR}(r_2)=\frac{5}{16}\,\frac{m_3}{m}\,|d|\Bigl(\frac{a_1}{r_2}\Bigr)^4\frac{c^2a_1}{Gm} .
  \end{gathered}
  \label{eq:ecrit}
\end{equation}
For $e_1\ll e_{\rm crit}$ the octupole forcing dominates the evolution of $\bm e_1$. Table~\ref{tab:ecrit} lists the critical eccentricities defined in Eq.~\eqref{eq:ecrit}. For PSR J0435+3233, $e_1$ is a factor $\sim40$ below both critical values at the outer periastron. For
PSR J0337+1715, $e_1$ is close to the forced value including the 1PN advance, and the periodic response
$\delta e_{\rm per}\simeq1.9\times10^{-5}$ is comparable to the free eccentricity inferred by \citet{Rafikov2014}. For
PSR J1618$-$3921 and PSR B1620$-$26 the observed inner eccentricity exceeds the estimated forced eccentricity, although
the low-eccentricity expansion remains applicable.

\begin{table*}[!htbp]
\centering\small
\caption{Characteristic scales. $e_{\rm crit}$ at the outer periastron $r_2=a_2(1-e_2)$; $e_{\rm f}$ from
Eq.~\eqref{eq:ef} without and with the 1PN advance; $\Delta e_{\rm oct}$ is the upper bound
$P_2\langle|\bm f_{\rm oct}|\rangle_2$ on the octupole change of $\bm e_1$ in one outer orbit; the last column is the 1PN
rotation signal $e_1\dot\omega_{\rm 1PN}T$ for $T=20$~yr. PSR J1618$-$3921: inner orbit and masses from
\citet{Grunthal2024}, tertiary scenario of \citet{Shukla2025} ($m_3=0.6\,M_\odot$, $P_2\simeq300$~yr, $e_2\simeq0.93$).
PSR B1620$-$26: inner orbit from \citet{Thorsett1999}, $m_1=1.35$, $m_2=0.34\,M_\odot$ and a $2.5\,M_{\rm J}$ planet with
$P_2=68$~yr, $e_2=0.13$ \cite{Sigurdsson2003,SigurdssonThorsett2005}.}
\label{tab:ecrit}
\setlength{\tabcolsep}{3pt}
\resizebox{\textwidth}{!}{%
\begin{tabular}{@{}lccccccccc@{}}
\toprule
System & $a_1/a_2$ & $d$ & $e_{\rm crit,Q}$ & $e_{\rm crit,GR}$ & $e_{\rm f}$ (Q) & $e_{\rm f}$ (Q+1PN)
  & $e_1$ & $\Delta e_{\rm oct}$ & $e_1\dot\omega_{\rm 1PN}T$\\
\midrule
J0435+3233 (B) & $3.7\times10^{-3}$ & 0.63 & $7.3\times10^{-3}$ & $5.8\times10^{-3}$ & $2.7\times10^{-3}$
  & $2.5\times10^{-4}$ & $1.6\times10^{-4}$ & $6.0\times10^{-6}$ & $4.8\times10^{-7}$\\
J0337+1715 & $2.7\times10^{-2}$ & 0.76 & $2.7\times10^{-2}$ & $7.3\times10^{-2}$ & $9.0\times10^{-4}$
  & $6.4\times10^{-4}$ & $6.9\times10^{-4}$ & --- & $3.0\times10^{-5}$\\
J1618$-$3921 & $3.1\times10^{-3}$ & 0.71 & $4.0\times10^{-2}$ & 4.8 & $1.9\times10^{-2}$
  & $8.6\times10^{-3}$ & $2.7\times10^{-2}$ & $1.7\times10^{-4}$ & $1.3\times10^{-5}$\\
B1620$-$26 & $3.9\times10^{-2}$ & 0.60 & $3.4\times10^{-2}$ & $4.9\times10^{-2}$ & $3.9\times10^{-3}$
  & $1.9\times10^{-3}$ & $2.5\times10^{-2}$ & $1.6\times10^{-6}$ & $3.9\times10^{-7}$\\
\bottomrule
\end{tabular}}
\end{table*}

\subsection{Laplace--Lagrange modes}\label{sec:LL}
For the nearly coplanar orbits the linearized DA equations reduce to
\begin{equation}
  \frac{d}{dt}\begin{pmatrix}z_1\\ z_2\end{pmatrix}
  ={\rm i}\begin{pmatrix}g_{\rm Q}+\kappa\dot\omega_{\rm 1PN} & B_1\\ B_2 & A_2\end{pmatrix}
  \begin{pmatrix}z_1\\ z_2\end{pmatrix},
\end{equation}
\begin{equation}
  \begin{gathered}
  A_2=\frac34\,n_2\frac{m_1m_2}{m^2}\Bigl(\frac{a_1}{a_2}\Bigr)^2,\\
  B_2=-\frac{15}{16}\,n_2\frac{m_1m_2(m_1-m_2)}{m^3}\Bigl(\frac{a_1}{a_2}\Bigr)^3,
  \end{gathered}
\end{equation}
with $B_1=-\nu/e_2$. In the effective linear theory that keeps the finite outer eccentricity in the coefficients,
$g_{\rm Q}\propto(1-e_2^2)^{-3/2}$, $A_2\propto(1-e_2^2)^{-2}$ and $B_1,B_2\propto(1-e_2^2)^{-5/2}$; classical LL theory sets
these factors to unity. For PSR J0337+1715, $e_2^2=1.25\times10^{-3}$, so the two versions differ by 0.2--0.3 percent in
the coefficients and by up to 2.5 percent in derived mode amplitudes; we use the effective theory unless stated. The
general solution is
\begin{equation}
  \begin{gathered}
  z_1=C_+v_{1+}{\rm e}^{{\rm i}g_+t}+C_-v_{1-}{\rm e}^{{\rm i}g_-t},\\
  z_2=C_+v_{2+}{\rm e}^{{\rm i}g_+t}+C_-v_{2-}{\rm e}^{{\rm i}g_-t},
  \end{gathered}
  \label{eq:modes}
\end{equation}
with a fast mode ($g_+$, dominated by the inner orbit) and a slow mode ($g_-$, dominated by the outer orbit). With the
parameters of \citet{Ransom2014}: $g_{\rm Q}=0.3008$, $\dot\omega_{\rm 1PN}=0.1224$, $A_2=0.02344$,
$B_1=-7.72\times10^{-3}$ and $B_2=-6.01\times10^{-4}$~deg\,yr$^{-1}$, eigenperiods of 851 and 15\,369~yr, and, from the
osculating timing elements at MJD~55920, a free (fast-mode) eccentricity of $2.57\times10^{-5}$, a forced
eccentricity of $6.83\times10^{-4}$ and a present apsidal precession of $0.0290$~deg\,yr$^{-1}$ (0.24 of the 1PN rate).
These reproduce \citet{Rafikov2014} to 0.2 percent.

\subsection{Analytic higher-order corrections}\label{sec:origin}
\begin{figure*}[!htbp]
\centering
\includegraphics[width=\textwidth]{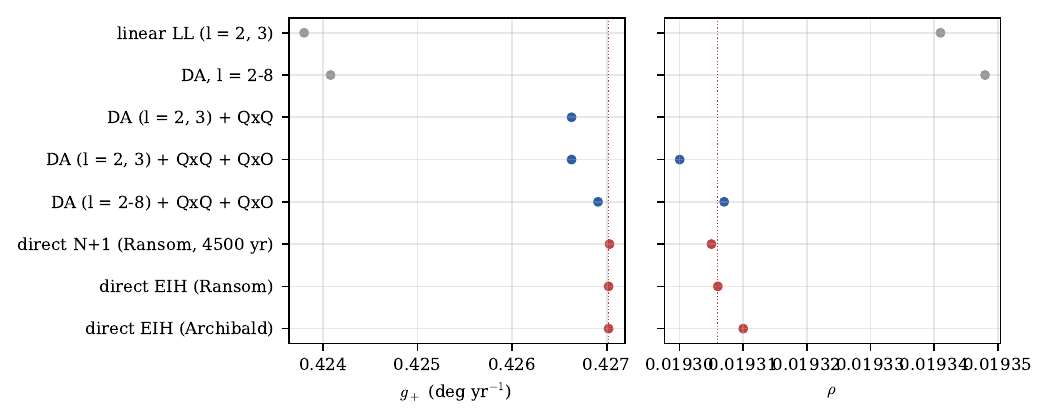}
\caption{PSR J0337+1715: $g_+$ and $\rho$ for the secular models of Table~\ref{tab:origin} (gray: DA; blue: DA with the
averaging corrections; red: direct integrations).}
\label{fig:origin}
\end{figure*}

A small error in the forced ratio can have a large effect on the inferred free mode.
We denote by $\rho$ the ratio of the inner to the outer eccentricity in the slow mode [Eq.~\eqref{eq:est}] and
compare the theory with fits to direct integrations of PSR J0337+1715 (Sec.~\ref{sec:fit}).
For the Ransom elements, the N+1 fit gives $g_+=0.42703$~deg\,yr$^{-1}$, 0.76\% above
the LL value of $0.42380$~deg\,yr$^{-1}$, and the EIH ratio $\rho=0.019306$ is
0.18\% below the LL value of 0.019341. The resulting shift
$e_2\Delta\rho\simeq-1.2\times10^{-6}$ explains why the LL decomposition of the
mean elements gives $\efree=3.1\times10^{-6}$ while EIH gives $1.95\times10^{-6}$.
We separate the effects of higher multipoles and the outer orbital phase
(Table~\ref{tab:origin} and Fig.~\ref{fig:origin}). The relevant scales are
$(a_1/a_2)^2=7.3\times10^{-4}$ and $n_2/n_1=5.0\times10^{-3}$ for $a_1/a_2=0.027$.

\paragraph{Higher multipoles.} Effective LL coefficients extracted from the DA Hamiltonian at the actual $e_2$
reproduce linear LL for $l=2,3$ exactly. The hexadecapole ($l=4$) raises $g_+$ by $2.8\times10^{-4}$~deg\,yr$^{-1}$
(0.07 percent) and lowers $\rho$ by 0.07 percent; $l=5$ raises $\rho$ by 0.10 percent; $l=6$--8 contribute nothing at
this precision.

\paragraph{Outer phase: analytic estimate.} For a coplanar, circular outer orbit, $\nh=(\cos n_2t,\sin n_2t,0)$ and
$\jh=\hat{\bm z}$, the quadrupole part of Eq.~\eqref{eq:lin} becomes, with $z=e_x+{\rm i}e_y$,
\begin{equation}
  \dot z={\rm i}g_0z+5{\rm i}g_{\rm Q}\,z^*{\rm e}^{2{\rm i}n_2t},\qquad g_0=g_{\rm Q}+\kappa\dot\omega_{\rm 1PN}.
\end{equation}
In the frame rotating with the tertiary, $z=w\,{\rm e}^{{\rm i}n_2t}$, the equation is autonomous,
$\dot w=-{\rm i}(n_2-g_0)w+5{\rm i}g_{\rm Q}w^*$, and its eigenfrequency gives the apsidal rate in the inertial frame,
\begin{equation}
  \begin{gathered}
  g_{\rm eff}=n_2-\sqrt{(n_2-g_0)^2-25g_{\rm Q}^2}\\
  =g_0+\frac{25g_{\rm Q}^2}{2(n_2-g_0)}+\dots,\\
  \frac{\Delta g}{g_{\rm Q}}\simeq\frac{25}{2}\frac{g_{\rm Q}}{n_2}=\frac{75}{8}\,\epsilon_{\rm SA},
  \end{gathered}
  \label{eq:brown}
\end{equation}
with $\epsilon_{\rm SA}=(a_1/a_2)^{3/2}m_3[m(m+m_3)]^{-1/2}(1-e_2^2)^{-3/2}$ and $g_{\rm Q}/n_2=\frac34\epsilon_{\rm SA}$ for a
circular outer orbit. This is the analog of the evection correction of lunar theory and the coplanar limit of the
Brown-type correction to doubly averaged dynamics \cite{Luo2016,Tremaine2023}. For PSR J0337+1715 ($g_{\rm Q}=0.3008$,
$n_2=401.8$~deg\,yr$^{-1}$, $\epsilon_{\rm SA}=1.0\times10^{-3}$) Eq.~\eqref{eq:brown} gives
$\Delta g=2.82\times10^{-3}$~deg\,yr$^{-1}$, independent of $\kappa$ to $10^{-6}$.

\paragraph{Outer phase: first-order averaging.} To include the actual outer eccentricity and the forcing, we write the
linear SA equations as $\dot{\bm e}=[\mathsf A_0+\widetilde{\mathsf A}(t)]\bm e+\bm f_0+\widetilde{\bm f}(t)$, where
$\mathsf A_0$, $\bm f_0$ are outer-orbit means and $\widetilde{\mathsf A}$, $\widetilde{\bm f}$ the periodic parts. With
$\bm e=\bm y+\mathsf U\bm y+\bm u$, $\dot{\mathsf U}=\widetilde{\mathsf A}$, $\dot{\bm u}=\widetilde{\bm f}$ (zero-mean periodic
solutions), the mean $\bm y$ obeys to first order in $n_2^{-1}$
\begin{equation}
  \begin{gathered}
  \dot{\bm y}=\bigl(\mathsf A_0+\Delta\mathsf A\bigr)\bm y+\bm f_0+\Delta\bm f,\\
  \Delta\mathsf A=\langle\widetilde{\mathsf A}\,\mathsf U\rangle,\quad \Delta\bm f=\langle\widetilde{\mathsf A}\,\bm u\rangle .
  \end{gathered}
  \label{eq:avg}
\end{equation}
$\Delta\mathsf A$ is the quadrupole--quadrupole (Q$\times$Q, Brown-type) term and $\Delta\bm f$ the quadrupole--octupole
(Q$\times$O) correction to the forcing. Both couplings appear in the general second-order
secular theory of hierarchical triples \cite{Will2021,ConwayWill2024}.
Here we evaluate their effects on the apsidal frequency and forced eccentricity
in the nearly circular, coplanar limit and derive the condition for cancellation
of their contributions to the forced eccentricity.

Evaluated numerically over the Kepler outer orbit ($e_2=0.0353$), Q$\times$Q raises
the apsidal rate by $2.828\times10^{-3}$~deg\,yr$^{-1}$ (Eq.~\eqref{eq:brown}: $2.829\times10^{-3}$ with the same $g_{\rm Q}$)
and lowers the forced eccentricity of a fixed outer orbit by 0.66 percent, while Q$\times$O raises it by 0.49 percent;
the net $-0.18$ percent agrees with a 900-yr SA-QO integration with the outer phase retained (forced eccentricity
$6.44777\times10^{-4}$ vs $6.44757\times10^{-4}$, $\kappa=1$; $9.04196$ vs $9.04173\times10^{-4}$, $\kappa=0$), and the
frequency shift agrees with that integration ($2.81\times10^{-3}$, resolution $5\times10^{-5}$). The frequency correction
alone would therefore lower $\rho$ by $\Delta g/(A_{11}-g_-)=0.71$ percent; the Q$\times$O correction of the forcing
compensates most of it.

\paragraph{Outer phase: analytic Q$\times$O term.} For coplanar orbits and to lowest order in $e_2$, both terms of
Eq.~\eqref{eq:avg} are analytic (Appendix~\ref{app:qo}). With $g_{\rm GR}=\dot\omega_{\rm 1PN}$,
\begin{equation}
  \begin{gathered}
  \frac{\Delta f_{\rm QO}}{f_0}\simeq\frac{13}{2}\frac{g_{\rm Q}}{n_2}=\frac{39}{8}\,\epsilon_{\rm SA},\\
  \frac{\Delta e_{\rm forced}}{e_{\rm forced}}\simeq\frac{13}{2}\frac{g_{\rm Q}}{n_2}
  -\frac{25}{2}\frac{g_{\rm Q}^2}{n_2(g_{\rm Q}+\kappa g_{\rm GR})},
  \end{gathered}
  \label{eq:qo}
\end{equation}
where the second expression is for a fixed outer orbit, with $z_{\rm forced}={\rm i}f_0/(g_{\rm Q}+\kappa g_{\rm GR})$
and $e_{\rm forced}=|f_0|/(g_{\rm Q}+\kappa g_{\rm GR})$. The ratio
$\Delta f_{\rm QO}/f_0$ is the ratio of the coefficients linear in $e_2$; both $f_0$ and $\Delta f_{\rm QO}$ vanish for a
circular outer orbit. For PSR J0337+1715 ($g_{\rm GR}=0.1224$~deg\,yr$^{-1}$) Eq.~\eqref{eq:qo} gives $+0.487$ percent
(Q$\times$O), $-0.665$ percent (Q$\times$Q) and $-0.179$ percent (net), against $+0.488$, $-0.663$ and $-0.179$ percent
from the numerical evaluation over the Kepler outer orbit; for $\kappa=0$ the Q$\times$Q term is $-0.936$ percent
($-0.930$ numerically). Including the slow precession of the outer apse to lowest order,
\begin{equation}
  \frac{\Delta\rho}{\rho}\simeq\frac{g_{\rm Q}}{2n_2}\Bigl[13-\frac{25\,g_{\rm Q}}{g_{\rm Q}+\kappa g_{\rm GR}-g_-}\Bigr],
  \label{eq:drho}
\end{equation}
which gives $-0.218$ percent, against $-0.212$ percent from the solution of Eq.~\eqref{eq:avg} for $l=2,3$ (0.019341 to
0.019300). The two corrections cancel for $\kappa g_{\rm GR}-g_-\simeq\frac{12}{13}g_{\rm Q}$; in PSR J0337+1715,
$\kappa g_{\rm GR}-g_-=0.099$~deg\,yr$^{-1}$ against $\frac{12}{13}g_{\rm Q}=0.278$~deg\,yr$^{-1}$, so the Q$\times$Q term
dominates. The cancellation has a simple interpretation. Writing $e_{\rm forced}\simeq|f|/D$ with
$D=g_{\rm Q}+\kappa g_{\rm GR}-g_-$, a first-order change gives $\Delta e_{\rm forced}/e_{\rm forced}\simeq\Delta f/f-\Delta D/D$.
The Q$\times$Q correction mainly changes the secular precession rate, $\Delta D\simeq\frac{25}{2}g_{\rm Q}^2/n_2$, whereas
the Q$\times$O correction changes the amplitude of the forcing, $\Delta f/f\simeq\frac{13}{2}g_{\rm Q}/n_2$. The net
contribution vanishes when the two relative corrections are equal, i.e.\ for $D=\frac{25}{13}g_{\rm Q}$. The net effect of these higher-order Newtonian terms on the forced eccentricity thus depends on the magnitude of
the relativistic advance. Equations~\eqref{eq:qo} and \eqref{eq:drho} assume coplanar orbits, a small outer eccentricity
(the coefficients are of lowest order in $e_2$), a negligible back-reaction on the outer orbit, and sufficient separation
from an apsidal secular resonance. In particular, since $e_{\rm forced}\propto1/(g_{\rm Q}+\kappa g_{\rm GR}-g_-)$, the
perturbative expansion of the forced ratio requires $|\Delta g_{\rm QQ}|\ll|g_{\rm Q}+\kappa g_{\rm GR}-g_-|$; this ratio is
$7\times10^{-3}$ for PSR J0337+1715.

\paragraph{Combined model.} In the frame of the outer apsis
($g_-=0.0235$~deg\,yr$^{-1}$), Eq.~\eqref{eq:avg} gives $\rho=0.019300$ for
$l=2,3$ and 0.019307 through $l=8$. With the same Ransom masses and elements, direct
integrations give 0.019305 (N+1) and 0.019306 (EIH). The relative discrepancy is
about $10^{-4}$, equivalent to at most $7\times10^{-8}$ in the forced eccentricity.
Both Archibald solutions give 0.019310 (Table~\ref{tab:origin}).
The combined model gives $g_+=0.42691$~deg\,yr$^{-1}$, within
$1.2\times10^{-4}$~deg\,yr$^{-1}$ of the direct N+1 value, or 3\% of the total correction.
The N+1 and EIH frequencies differ by only $10^{-5}$~deg\,yr$^{-1}$, and the outer
1PN advance is $2\times10^{-5}$~deg\,yr$^{-1}$.
For the free eccentricities in Sec.~\ref{sec:fit}, we use the ratio fitted to each
direct integration.

\begin{table*}[!htbp]
\centering\small
\caption{Fast-mode frequency and forced ratio of PSR J0337+1715 for the hierarchy of secular models and the direct
integrations. Q$\times$Q and Q$\times$O: first-order averaging terms of Eq.~\eqref{eq:avg}. The initial conditions of
the direct integrations are those of Table~\ref{tab:conv}.}
\label{tab:origin}
\begin{tabular}{lcc}
\toprule
Model & $g_+$ (deg\,yr$^{-1}$) & $\rho$\\
\midrule
Linear LL ($l=2,3$)                         & 0.42380 & 0.019341\\
Nonlinear DA, $l=2,3$                       & 0.42380 & 0.019341\\
DA, $l=2$--4                                & 0.42408 & 0.019328\\
DA, $l=2$--8                                & 0.42408 & 0.019348\\
DA ($l=2,3$) + Q$\times$Q, Eq.~\eqref{eq:brown} & 0.42662 & ---\\
DA ($l=2,3$) + Q$\times$Q + Q$\times$O, Eq.~\eqref{eq:avg} & 0.42663 & 0.019300\\
DA ($l=2$--8) + Q$\times$Q + Q$\times$O      & 0.42691 & 0.019307\\
Direct N+1 (Ransom elements, 4500 yr)       & 0.42703 & 0.019305\\
Direct EIH (Ransom elements, 900 yr)        & 0.42702 & 0.019306\\
Direct EIH (Archibald table elements, $\Delta=0$, 900 yr) & 0.42702 & 0.019310\\
Direct EIH+SEP (primary-fit elements, $\hat\Delta$, 1800 yr) & 0.42699 & 0.019310\\
\bottomrule
\end{tabular}
\end{table*}

\section{Reanalysis of PSR J0337+1715}\label{sec:j0337}

We apply the mode decomposition of Sec.~\ref{sec:LL} to PSR J0337+1715 and measure the periodic contribution to the
inferred free eccentricity. Direct integrations determine the mode amplitudes. We then use the timing data products of
Sec.~\ref{sec:data} to propagate the correlated parameter uncertainties, and we compare the result with an independent timing
solution. The higher-order theory of Sec.~\ref{sec:origin} explains the fitted frequencies and amplitude ratio
independently of these measurements.

\subsection{Periodic contributions to the osculating eccentricity}\label{sec:periodic}
\begin{figure*}[!htbp]
\centering
\includegraphics[width=\textwidth]{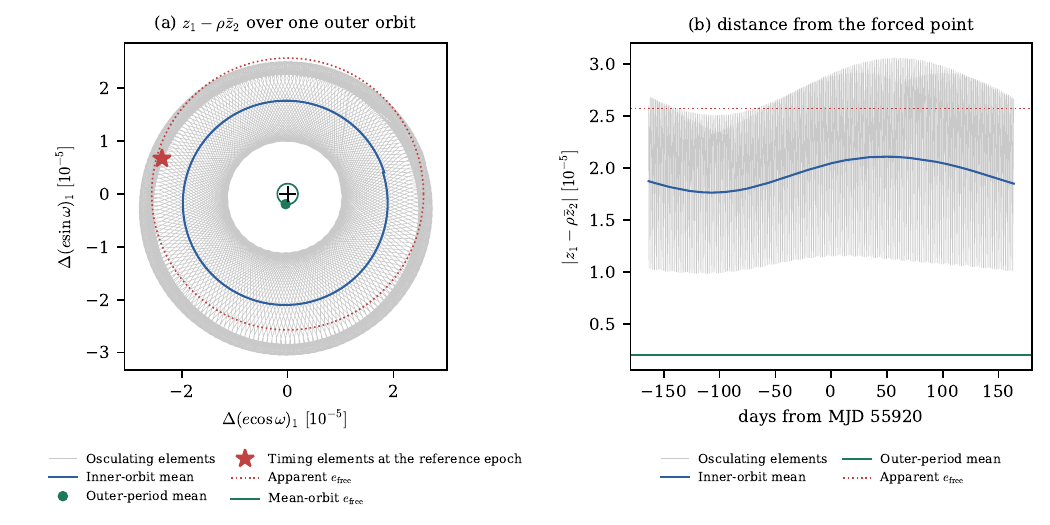}
\caption{PSR J0337+1715: inner eccentricity vector relative to the forced point $\rho\bar z_2$ during one outer orbit
centered on MJD~55920 (EIH integration from the elements of \citet{Ransom2014}). Gray: osculating elements; blue:
inner-orbit mean; green dot: outer-period mean; star: timing elements at the reference epoch. Dotted circle: apparent
free eccentricity from the osculating elements; green circle: mean-orbit free eccentricity. The Ransom \textit{et al.}
initial conditions are used here to illustrate the periodic contributions. The smaller free eccentricity obtained from
the Archibald \textit{et al.} timing solution is discussed below.}
\label{fig:j0337}
\end{figure*}

The Laplace--Lagrange (LL) modes describe mean elements. Applying the decomposition
directly to osculating elements assigns part of the periodic response to the free mode.
For the Ransom initial conditions, the EIH eccentricity vector at the reference epoch differs
from its outer-period mean by $2.5\times10^{-5}$ (Fig.~\ref{fig:j0337}).
The inner- and outer-period contributions have magnitudes $1.4\times10^{-5}$ and
$1.96\times10^{-5}$, respectively. The latter agrees with Eq.~\eqref{eq:dper}.
Together these variations account for most of the previously inferred $2.6\times10^{-5}$.
Averaging also reduces the apsidal offset $\omega_1-\omega_2$ for the
\citet{Archibald2018} elements from $1.94^\circ$ to $0.002^\circ$.

\subsection{Direct determination of the secular modes}\label{sec:fit}
\paragraph{Estimator.} Define the forced ratio of the slow mode, $\rho=v_{1-}/v_{2-}$. From Eq.~\eqref{eq:modes},
\begin{equation}
  z_1-\rho z_2=C_+\bigl(v_{1+}-\rho\,v_{2+}\bigr)\,{\rm e}^{{\rm i}g_+t}\equiv c\,{\rm e}^{{\rm i}g_+t},
  \label{eq:est}
\end{equation}
so that the complex free eccentricity $z_{\rm free}=z_1-\rho z_2$ rotates at $g_+$ with a constant amplitude
$\efree=|z_{\rm free}|$. The constant $c$ is the inner component of the
fast mode, $C_+v_{1+}$, corrected by $-\rho\,C_+v_{2+}$; since $|v_{2+}/v_{1+}|\simeq|B_2|/(g_+-A_2)=1.5\times10^{-3}$,
this correction is $3\times10^{-5}$ of $\efree$ and negligible. Motivated by Eq.~\eqref{eq:est}, we fit the outer-period mean of the
direct solution using
\begin{equation}
  \bar z_1(t)=\rho\,\bar z_2(t)+c\,{\rm e}^{{\rm i}gt}+c_0 ,
  \label{eq:fit}
\end{equation}
with complex $\rho$, $c$, $c_0$ and real $g$ estimated simultaneously (linear least squares for $\rho$, $c$, $c_0$ on a
grid of $g$, refined parabolically), uniform weights and one sample per $\sim20$ inner periods. The constant $c_0$ does
not occur in the two-mode solution; it absorbs a possible constant offset of the mean elements, e.g.\ from the filter.
The fits give $|c_0|\le1.3\times10^{-8}$ and $\le2\times10^{-9}$ for windows of $\ge900$~yr, ${\rm Im}\,\rho\le4\times10^{-7}$,
and omitting $c_0$ changes $\efree$ by less than $0.2$ percent.

\begin{figure*}[!htbp]
\centering
\includegraphics[width=\textwidth]{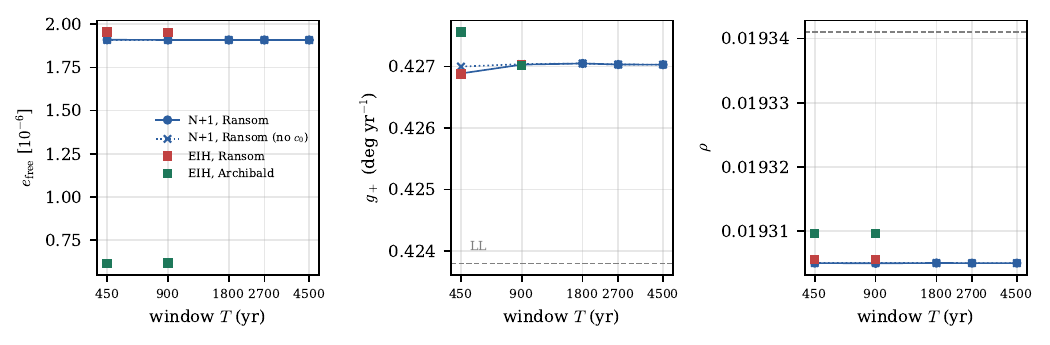}
\caption{PSR J0337+1715: fitted free eccentricity, fast-mode frequency and forced ratio versus the window length $T$
(N+1 from the Ransom elements, with and without $c_0$; EIH from both published solutions). Dashed: linear LL values.}
\label{fig:conv}
\end{figure*}

\paragraph{Convergence.} The windows in Table~\ref{tab:conv} and Fig.~\ref{fig:conv}
span 450--4500~yr, or roughly half to five fast-mode cycles.
For the Ransom elements in N+1, $\efree$ varies by only 0.1\% and $\rho$ is stable
to $10^{-6}$. For $T\ge900$~yr, $g_+=0.42703\pm0.00002$~deg\,yr$^{-1}$.
The outer-period filter sets the rms residual. Switching from N+1 to EIH changes
$\efree$ by 2\%.

\begin{figure*}[!htbp]
\centering
\includegraphics[width=\textwidth]{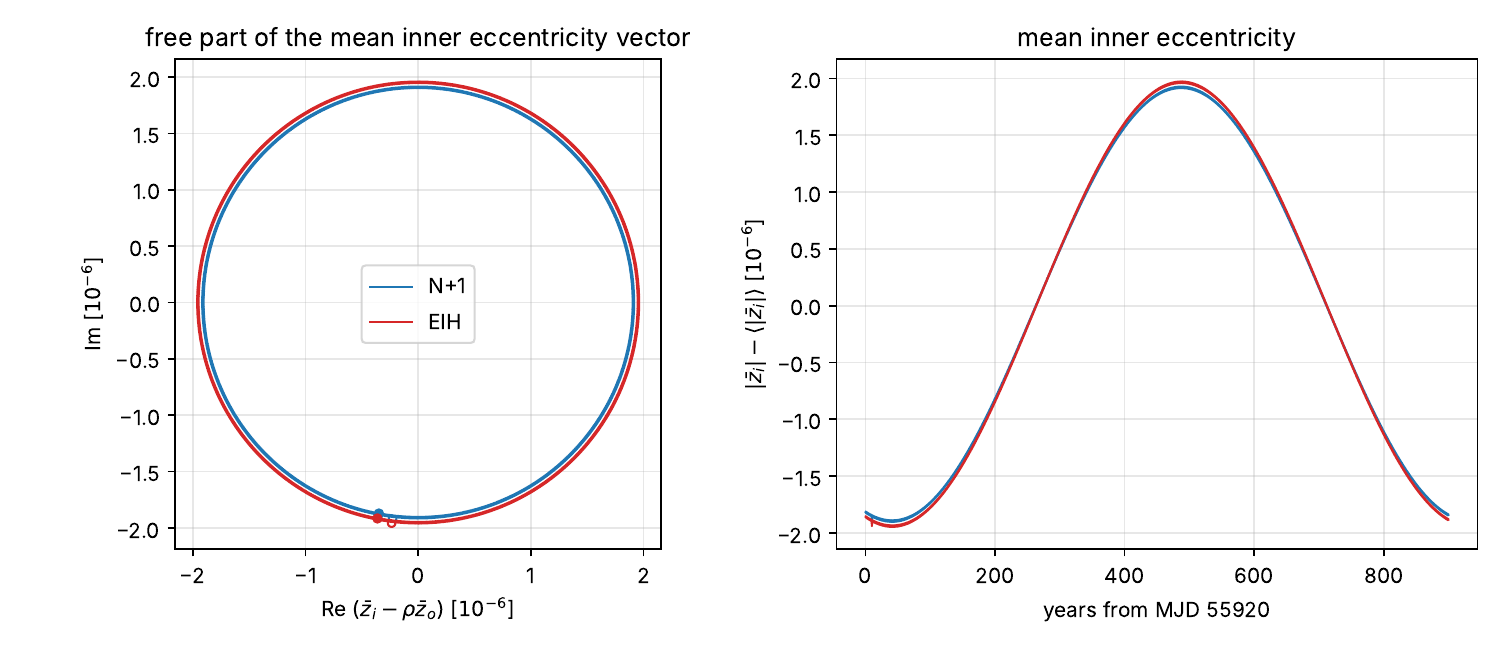}
\caption{PSR J0337+1715, 900-yr direct integrations from the elements of \citet{Ransom2014} (N+1 and EIH). Left:
free part $\bar z_1-\rho\bar z_2-c_0$ of the outer-period mean inner eccentricity vector; the dot marks MJD~55920.
Right: mean inner eccentricity minus its average.}
\label{fig:circle}
\end{figure*}

For the Archibald solution, the initial elements and the fitted SEP
parameter must be used consistently (Sec.~\ref{sec:sep}).
The primary fit with $\hat\Delta$ and the fully GR-conditioned fit with $\Delta=0$
give free vectors within $3.2\times10^{-9}$ and $1.0\times10^{-8}$, respectively,
of the local estimates in Sec.~\ref{sec:cov}. Both directions agree to $0.1^\circ$.
Extending the primary-fit integration from 900 to 1800~yr leaves the amplitude
unchanged at the precision shown, although $g_+$ converges more slowly.
Figure~\ref{fig:circle} shows the free vector over one cycle.

\begin{table*}[!htbp]
\centering\small
\caption{Fit of Eq.~\eqref{eq:fit} to the outer-period mean of direct integrations of PSR J0337+1715 for different
window lengths $T$. rms: residual of the fit.}
\label{tab:conv}
\resizebox{\textwidth}{!}{%
\begin{tabular}{lccccccc}
\toprule
Dynamics, elements & $T$ (yr) & $g$ (deg\,yr$^{-1}$) & $\rho$ & $\efree$ [$10^{-6}$] & no $c_0$ & $|c_0|$ [$10^{-9}$] & rms [$10^{-10}$]\\
\midrule
N+1, Ransom & 450 & 0.42689 & 0.019305 & $1.910$ & $1.909$ & $9.4$ & $9.2$\\
N+1, Ransom & 900 & 0.42703 & 0.019305 & $1.909$ & $1.909$ & $1.1$ & $6.5$\\
N+1, Ransom & 1800 & 0.42705 & 0.019305 & $1.909$ & $1.909$ & $0.1$ & $4.7$\\
N+1, Ransom & 2700 & 0.42703 & 0.019305 & $1.909$ & $1.909$ & $0.4$ & $4.7$\\
N+1, Ransom & 4500 & 0.42703 & 0.019305 & $1.908$ & $1.908$ & $0.5$ & $5.4$\\
EIH, Ransom & 450 & 0.42688 & 0.019306 & $1.954$ & $1.953$ & $10.4$ & $9.2$\\
EIH, Ransom & 900 & 0.42702 & 0.019306 & $1.953$ & $1.953$ & $1.3$ & $6.5$\\
EIH, Archibald table, $\Delta=0$ & 450 & 0.42756 & 0.019310 & $0.617$ & $0.618$ & $12.6$ & $9.1$\\
EIH, Archibald table, $\Delta=0$ & 900 & 0.42702 & 0.019310 & $0.618$ & $0.618$ & $1.7$ & $6.5$\\
EIH+SEP, primary fit, $\hat\Delta$ & 450 & 0.42624 & 0.019310 & $0.529$ & $0.528$ & $12$ & $9.1$\\
EIH+SEP, primary fit, $\hat\Delta$ & 900 & 0.42691 & 0.019310 & $0.528$ & $0.528$ & $1.3$ & $6.5$\\
EIH+SEP, primary fit, $\hat\Delta$ & 1800 & 0.42699 & 0.019310 & $0.528$ & $0.528$ & $0.1$ & $4.7$\\
EIH, fully GR-conditioned, $\Delta=0$ & 450 & 0.42625 & 0.019309 & $0.522$ & $0.521$ & $12$ & $9.1$\\
EIH, fully GR-conditioned, $\Delta=0$ & 900 & 0.42692 & 0.019309 & $0.521$ & $0.521$ & $1.4$ & $6.5$\\
\bottomrule
\end{tabular}}
\end{table*}

\subsection{SEP parameter and timing initial conditions}\label{sec:sep}
\paragraph{Local estimator.} The two vectors in $\bar{\bm e}_1-\rho\bar{\bm e}_2$
each have magnitude $\simeq6.8\times10^{-4}$. The first-order change in their difference is
\begin{equation}
  \delta\bm e_{\rm free}=\delta\bar{\bm e}_1-\rho\,\delta\bar{\bm e}_2-\bar{\bm e}_2\,\delta\rho ,
\end{equation}
so a relative error of $10^{-3}$ in $\rho$ alone shifts the free vector by $6.8\times10^{-7}$.
To propagate the timing errors efficiently, we combine the mean over one outer orbit of the EIH
solution at the reference epoch with the fitted $\rho$, scaling its mass dependence by the LL ratio.
We calculate derivatives by finite differences. Section~\ref{sec:fit} compares this estimate
with the long integrations.

\paragraph{Kepler initial state and $\Delta$.} The elements of \citet{Archibald2018} were fitted together with the
parameter $\Delta=m_{\rm G}/m_{\rm I}-1$ of the pulsar, which enters only the equations of motion: the initial state is
the Kepler state built from the inertial masses \cite{Archibald2018code}. With $\Delta$, the relative acceleration of
the inner pair is $\ddot{\bm r}=-Gm(1+\Delta)\bm r/r^3$, so the eccentricity vector of the actual orbit,
$\bm e_\Delta=\bm v\times\bm h/[Gm(1+\Delta)]-\hat{\bm r}$, differs from the Kepler vector
$\bm e_{\rm K}=\bm v\times\bm h/(Gm)-\hat{\bm r}$ of the same initial state $(\bm r,\bm v)$:
\begin{equation}
  \begin{split}
  \bm e_\Delta&=\frac{\bm e_{\rm K}+\hat{\bm r}}{1+\Delta}-\hat{\bm r}
  =\bm e_{\rm K}-\Delta\,(\bm e_{\rm K}+\hat{\bm r})+\mathcal O(\Delta^2)\\
  &\simeq\bm e_{\rm K}-\Delta\,\hat{\bm r}(t_0).
  \end{split}
  \label{eq:sep}
\end{equation}
At fixed timing elements a change of $\Delta$ therefore adds a free eccentricity of magnitude $|\Delta|$, directed
opposite to the inner relative position at the reference epoch $t_0$. A timing fit can compensate it with
$\delta\bm e_{\rm K}\simeq\hat{\bm r}(t_0)\,\delta\Delta$, which leaves the actual orbit, and hence $\efree$, unchanged; this
is the near-degenerate direction of the published covariance (Sec.~\ref{sec:cov}).

We distinguish two derivatives. The fixed-element response is the vector
$\bm J_\Delta\equiv(\partial\bm e_{\rm free}/\partial\Delta)_{\bm\theta}$, at fixed timing elements $\bm\theta$. The
derivative along the correlated direction of the fit is
\begin{equation}
  \frac{d\efree}{d\Delta}\equiv\hat{\bm u}\cdot\Bigl(\bm J_\Delta+\sum_i\frac{\partial\bm e_{\rm free}}{\partial\theta_i}\,
  b_i\Bigr),\qquad b_i=\frac{C_{\theta_i\Delta}}{C_{\Delta\Delta}},
  \label{eq:dmode}
\end{equation}
with $\hat{\bm u}$ the unit vector along $\bm e_{\rm free}$ and $b_i$ the regression of the elements on $\Delta$ in the
fit covariance; it measures how the inferred free eccentricity changes when $\Delta$ and the elements vary together as
the data allow.

We added the Newtonian SEP terms to the EIH equations (pulsar accelerations multiplied by $1+\Delta$; gravitational mass
$m_{\rm p}(1+\Delta)$ for the companions). At the Archibald epoch, $|\bm J_\Delta|=0.99$, directed along $+\epsilon_{1,1}$, which is
$-\hat{\bm r}(t_0)$ to $4^\circ$. To test Eq.~\eqref{eq:sep} we moved the inner orbital phase at the epoch through a full
orbit by shifting $t_{\rm asc,1}$ in steps of $P_1/8$. $\bm J_\Delta$ follows $-\hat{\bm r}(t_0)$ at every phase, with
$|\bm J_\Delta|=0.96$--$1.04$; the residual $\bm R_\Delta=\bm J_\Delta+\hat{\bm r}(t_0)$ has length 0.039, independent of
the inner phase to $10^{-3}$. The eccentricity component correlated with $\Delta$ is therefore set by the inner phase
at the reference epoch; for the Archibald epoch it is $\epsilon_{1,1}$.

The residual has two further origins, both fixed by the outer orbit. First, with $\hat{\bm n}_3$ the unit vector from the
inner barycenter to the tertiary, the differential acceleration $\bm A_\Delta=\Delta\,(Gm_3/r_2^2)\,\hat{\bm n}_3$ on the
pulsar changes the inner eccentricity at the inner-orbit average rate $\langle\dot{\bm e}\rangle=-(3/2n_1a_1)\,\jh\times\bm A_\Delta$.
For coplanar prograde orbits and $n_2\gg g$ this forces a polarized eccentricity
\begin{equation}
  \bm e_{\rm pol}(t)\simeq-\frac32\,\Delta\,\frac{m_3}{M}\frac{n_2a_2}{n_1a_1}\,\hat{\bm n}_3(t),
\end{equation}
which rotates with the tertiary. In complex form, $\dot z={\rm i}gz+F\Delta{\rm e}^{{\rm i}n_2t}$ has, for a given initial
state, the solution $z(t)=[z(t_0)-z_{\rm pol}(t_0)]{\rm e}^{{\rm i}g(t-t_0)}+z_{\rm pol}(t)$: the outer-period mean removes
$z_{\rm pol}(t)$, but $-z_{\rm pol}(t_0)$, i.e.\ $+\frac32\Delta(m_3/M)(n_2a_2/n_1a_1)\,\hat{\bm n}_3(t_0)$, enters the free
mode. Second, the Kepler initial state of the outer orbit is also built with inertial masses. With the pulsar's
gravitational mass $m_{\rm p}(1+\Delta)$, the inner barycenter is accelerated toward the tertiary by
$(Gm_3/r_2^2)(1+m_{\rm p}\Delta/m)$ and the tertiary toward it by $G(m+m_{\rm p}\Delta)/r_2^2$, so the outer relative motion has
$\delta(GM)_{\rm eff}/GM=(m_{\rm p}/m)\Delta$. By Eq.~\eqref{eq:sep} applied to the outer orbit (whose relative vector in
the timing convention points from the tertiary to the inner barycenter), $\bar{\bm e}_2$ changes by
$(m_{\rm p}/m)\Delta\,\hat{\bm n}_3(t_0)$ and $\bm e_{\rm free}$ by $-\rho$ times this. Together,
\begin{equation}
  \begin{split}
  \bm R_\Delta&\simeq\Bigl[\frac32\frac{m_3}{M}\frac{n_2a_2}{n_1a_1}-\rho\frac{m_{\rm p}}{m}\Bigr]\hat{\bm n}_3(t_0)\\
  &=(0.0553-0.0170)\,\hat{\bm n}_3(t_0)=0.0384\,\hat{\bm n}_3(t_0).
  \end{split}
  \label{eq:rdelta}
\end{equation}
Varying the outer phase at the epoch in steps of $P_2/8$ confirms this: $\bm R_\Delta$ stays along $\hat{\bm n}_3(t_0)$ to
$2^\circ$, and its length, $0.035$--$0.043$ (mean 0.039), follows the variation of $r_2$ along the eccentric outer orbit,
in agreement with Eq.~\eqref{eq:rdelta}. $\bm R_\Delta$ is part of the fixed-element response and, like the initial-state
term, is absorbed along the correlated direction of the fit.

\paragraph{The fitted $\Delta$.} The primary fit in the public analysis of \citet{Archibald2018code} has
$\hat\Delta=-1.09\times10^{-6}$ with a statistical error of $1.9\times10^{-7}$ (the published bound, dominated by
systematics, is $|\Delta|<2.6\times10^{-6}$ at 95 percent confidence). With $\hat\Delta$ in the dynamics the free
eccentricity of the mean orbit is $5.3\times10^{-7}$ for the elements of that fit and $4.7\times10^{-7}$ for the published
table values, which differ from them by about $0.3\sigma$, coherently along the $\Delta$ mode. With $\Delta=0$ the same
table values give $6.0\times10^{-7}$: the free vector changes by $|\Delta\bm e_{\rm free}|=1.1\times10^{-6}$ and is
reversed, and the similar magnitude is accidental. With $\hat\Delta$ the free vector is nearly antiparallel to the forced
one.

\subsection{Statistical inference of the free eccentricity}\label{sec:cov}
We propagate the parameter covariance of Eq.~\eqref{eq:covdata}, recovered from the public per-TOA
derivatives, to the free eccentricity.

Our reference fit fixes $\delta\gamma=\delta\beta=0$ and propagates the joint uncertainty
in the elements and $\Delta$, marginalizing over nuisance parameters. The fitted PPN
deviations lie only 0.0005 and 0.03 standard deviations from zero, respectively.
The fully GR-conditioned solution also fixes $\Delta=0$. The PPN-marginalized covariance
allows both PPN parameters to vary. A free $\beta$ would introduce an uncertainty of
$\sim2\times10^{-3}$~deg\,yr$^{-1}$ in the apsidal rate, well above the conservative
spin--orbit bound in Sec.~\ref{sec:sens}. Our quoted free eccentricity assumes GR values
for the PPN parameters.

\begin{figure*}[!t]
\centering
\includegraphics[width=\textwidth]{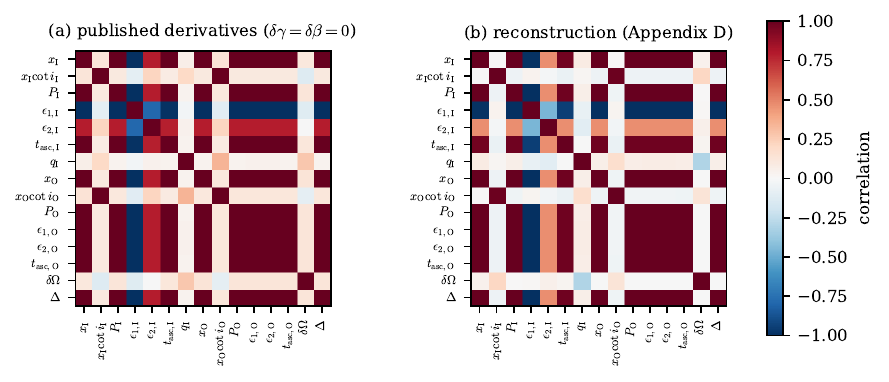}
\caption{Correlation matrices of the orbital parameters of \citet{Archibald2018}: (a) from the published per-TOA
derivatives, conditioned on $\delta\gamma=\delta\beta=0$; (b) from our reconstruction (Appendix~\ref{app:cov}). The block
of strong correlations is the $\Delta$ mode.}
\label{fig:cov}
\end{figure*}

\begin{figure}[!htbp]
\centering
\includegraphics[width=\columnwidth]{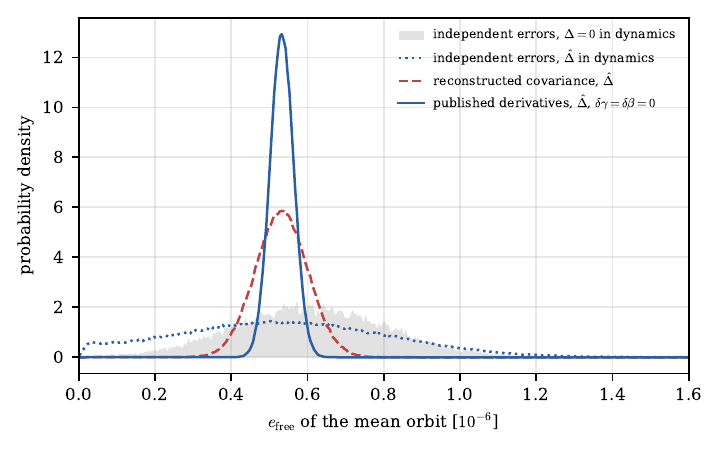}
\caption{PSR J0337+1715: distribution of the free eccentricity of the mean orbit for the solution of
\citet{Archibald2018}. Gray: independent errors with $\Delta=0$ in the dynamics; dotted: independent errors with
$\hat\Delta$; dashed: reconstructed covariance (Appendix~\ref{app:cov}) with $\hat\Delta$; solid: covariance from the
published derivatives with $\hat\Delta$ and $\delta\gamma=\delta\beta=0$ (adopted). The table elements give
$4.7\times10^{-7}$, the Ransom elements $1.96\times10^{-6}$ and the osculating elements $2.6\times10^{-5}$ (beyond the
axis).}
\label{fig:efree}
\end{figure}

The published covariance confirms the degeneracy of Eq.~\eqref{eq:sep} (Fig.~\ref{fig:cov}): the correlation of $\epsilon_{1,1}$ with
$\Delta$ is $-0.9986$ ($-0.958$ if $\delta\gamma$ and $\delta\beta$ are also marginalized), and along the $\Delta$ mode
$\epsilon_{1,1}$ changes by $b_{\epsilon_{1,1}}=-0.994$ per unit $\Delta$, so that $d\efree/d\Delta=-0.002$
[Eq.~\eqref{eq:dmode}], against $|\bm J_\Delta|=0.99$ at fixed elements. This mode
explains why the published error of $\epsilon_{1,1}$ is 11.5 times that of $\epsilon_{2,1}$. With $\hat\Delta$ in the
dynamics, the median and the 16--84 and 95 percent quantiles of $\efree=|\bm e_{\rm free}|$ (sampled from the bivariate
normal distribution of $\bm e_{\rm free}$) are
\begin{equation}
  \begin{gathered}
  \efree=(5.3\pm0.3_{\rm stat})\times10^{-7},\\
   \efree<5.8\times10^{-7}\ (95\ \mbox{percent, statistical})
  \end{gathered}
  \label{eq:efree}
\end{equation}
(Fig.~\ref{fig:efree}). The fully GR-conditioned solution moves the elements along the mode and gives the same result
($5.31\times10^{-7}$, $\sigma=3.1\times10^{-8}$), and adding along the mode the scatter of $\Delta$ in the simulated data
sets of \citet{Archibald2018code} ($7.4\times10^{-7}$) changes nothing. The inferred free eccentricity is insensitive to
the treatment of $\Delta$, provided that the timing elements and the dynamical model are varied consistently along the
correlated parameter direction. The PPN-marginalized covariance, which ignores the dynamical effect of $\delta\gamma$ and
$\delta\beta$, gives
$\sigma=7.3\times10^{-8}$ and a 95 percent limit of $6.5\times10^{-7}$; ignoring all correlations gives
$\sigma=2.85\times10^{-7}$, because the large error of $\epsilon_{1,1}$ is then not canceled (Table~\ref{tab:covmodels}).
The residuals have $\chi^2/N=1.35$; the published uncertainties are not rescaled by it, and doing so would increase
$\sigma$ by 16 percent. An independent reconstruction of the covariance from the public TOAs (Appendix~\ref{app:cov})
reproduces $r_{\epsilon_{1,1},\Delta}$ to 0.006 and serves as a check.

\begin{table*}[!htbp]
\centering\small
\caption{PSR J0337+1715: statistical uncertainty of $\efree$ for different covariance models (Archibald solution,
primary-fit elements, $\hat\Delta$ in the dynamics). $\sigma$: standard deviation along $\bm e_{\rm free}$.}
\label{tab:covmodels}
\resizebox{\textwidth}{!}{%
\begin{tabular}{lccc}
\toprule
Covariance model & $r_{\epsilon_{1,1},\Delta}$ & $\sigma(\efree)$ & 95 percent limit\\
\midrule
independent published errors & 0 & $2.85\times10^{-7}$ & $1.0\times10^{-6}$\\
published derivatives, PPN-marginalized & $-0.958$ & $7.3\times10^{-8}$ & $6.5\times10^{-7}$\\
published derivatives, GR PPN parameters with free $\Delta$ (adopted) & $-0.9986$ & $3.1\times10^{-8}$ & $5.8\times10^{-7}$\\
published derivatives, fully GR-conditioned ($\delta\gamma=\delta\beta=\Delta=0$) & --- & $3.1\times10^{-8}$ & $5.8\times10^{-7}$\\
reconstruction (Appendix~\ref{app:cov}; calibrated and variants) & $-0.990$ to $-0.999$ & $(3.5$--$7.5)\times10^{-8}$ & $(6.1$--$6.4)\times10^{-7}$\\
\bottomrule
\end{tabular}}
\end{table*}

\subsection{Astrophysical and numerical systematics}\label{sec:sens}
\paragraph{Origin of additional apsidal precession.} An apsidal precession $\delta g$ of the inner orbit not contained in
the dynamics changes the forced ratio, $\rho(\delta g)\simeq\rho_0/(1+\delta g/D)$ with $D=A_{11}-g_-=0.400$~deg\,yr$^{-1}$.
Its physical sources are the tidal and rotational distortions of the inner white dwarf and spin--orbit coupling. For a
circular orbit the classical rates are \cite{Sterne1939}
\begin{equation}
  \begin{gathered}
  \delta g_{\rm tide}=\frac{15}{2}\,n_1k_2\frac{m_{\rm p}}{m_{\rm c}}\Bigl(\frac{R_{\rm c}}{a_1}\Bigr)^5,\\
  \delta g_{J_2}=\frac12\,n_1k_2\frac{m_{\rm p}+m_{\rm c}}{m_{\rm c}}\Bigl(\frac{R_{\rm c}}{a_1}\Bigr)^5s^2\\
  =\frac{1}{15}\Bigl(1+\frac{m_{\rm c}}{m_{\rm p}}\Bigr)s^2\,\delta g_{\rm tide},
  \end{gathered}
  \label{eq:tide}
\end{equation}
with $s=\Omega_{\rm c}/n_1$ and $k_2$ the tidal Love number (twice the apsidal motion constant of the classical formulae);
both are prograde for a spin aligned with the orbit. \citet{LuanGoldreich2014} use $m_{\rm p}/m_{\rm c}$ instead of
$(m_{\rm p}+m_{\rm c})/m_{\rm c}$ in the rotational term; retaining the finite mass ratio increases the rotational
contribution by about 14 percent relative to their expression. With $R_{\rm c}=0.091\pm0.005\,R_\odot$ \cite{Kaplan2014}
the rates scale as $R_{\rm c}^5$ ($\pm28$ percent) and, more strongly, with $k_2$. A helium-core white dwarf with an extended
hydrogen envelope has $k_2\simeq0.01$ \cite{Archibald2018}, giving $\delta g_{\rm tide}=1.8\times10^{-5}$~deg\,yr$^{-1}$
($3\times10^{-5}$ in Ref.~\cite{Archibald2018}); an $n=1.5$ polytrope, $k_2\simeq0.29$, as adopted by \citet{LuanGoldreich2014},
gives $5.2\times10^{-4}$~deg\,yr$^{-1}$. Their rates, $(0.0315$ and $0.00210)\times10^{-11}$~s$^{-1}$ for tides and synchronous
rotation, correspond to $6.08\times10^{-4}$~deg\,yr$^{-1}$ in total and are kept for comparison (Table~\ref{tab:wd}). The
spin--orbit terms have a sign that depends on the spin orientation: at most $2\times10^{-5}$~deg\,yr$^{-1}$ for the pulsar
[$3(2+3m_{\rm c}/2m_{\rm p})GS_{\rm p}/(c^2a_1^3)$, $P_{\rm s}=2.73$~ms, $I=10^{45}$~g\,cm$^2$] and $3\times10^{-6}$~deg\,yr$^{-1}$
for a synchronously rotating white dwarf. The bound of $3\times10^{-4}$~deg\,yr$^{-1}$ given by \citet{Archibald2018} for a
white dwarf rotating once per minute concerns the precession of the orbital plane, which vanishes for an exactly aligned
spin, and such a rotation exceeds the break-up rate of the white dwarf (period
$2\pi(R_{\rm c}^3/Gm_{\rm c})^{1/2}\simeq619$~s); we use it only as an extreme sensitivity test.

\begin{figure*}[!htbp]
\centering
\includegraphics[width=\textwidth]{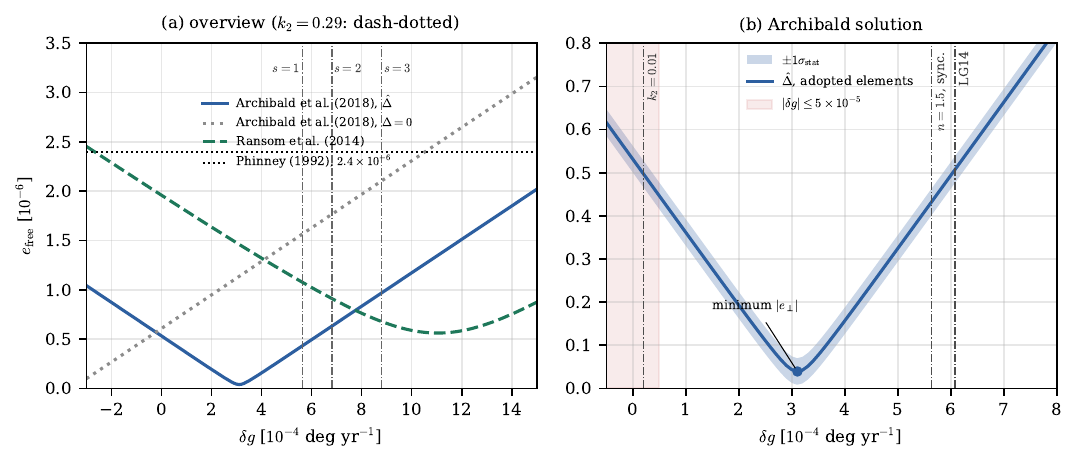}
\caption{PSR J0337+1715: free eccentricity of the mean orbit inferred with an additional apsidal precession $\delta g$ of the
inner orbit. (a) Overview for the elements of \citet{Archibald2018} with $\hat\Delta$ in the dynamics (solid) and with
$\Delta=0$ (dotted gray), and for those of \citet{Ransom2014} (dashed); dash-dotted: an $n=1.5$ polytropic white dwarf
($k_2=0.29$) rotating at $s=1$, 2, 3 times the synchronous rate; black dotted: the fluctuation--dissipation level of
\citet{Phinney1992}, $2.4\times10^{-6}$. (b) Archibald solution with the 68 percent statistical band; dash-dotted: $k_2=0.01$,
the synchronous polytrope and the rates of \citet{LuanGoldreich2014}; dot: minimum $|e_\perp|$ [Eq.~\eqref{eq:geom}]; shaded:
$|\delta g|\le5\times10^{-5}$~deg\,yr$^{-1}$.}
\label{fig:spin}
\end{figure*}

\paragraph{Geometry of $\efree(\delta g)$.} Because $\delta g$ changes only $\rho$, the free vector moves along the
forced one, $\bm e_{\rm free}(\delta g)=\bm e_{\rm free}(0)+[\delta g/(D+\delta g)]\,\bm e_{\rm forced}(0)$. With $e_\parallel$
and $e_\perp$ the components of $\bm e_{\rm free}(0)$ along and perpendicular to $\bm e_{\rm forced}$,
\begin{equation}
  \begin{gathered}
  \efree(\delta g)=\Bigl[e_\perp^2+\Bigl(e_\parallel+e_{\rm forced}\frac{\delta g}{D+\delta g}\Bigr)^2\Bigr]^{1/2},\\
   \efree^{\min}=|e_\perp|,\\
   \delta g_{\min}\simeq-D\,\frac{e_\parallel}{e_{\rm forced}} .
  \end{gathered}
  \label{eq:geom}
\end{equation}
For the adopted solution $e_\parallel=(-5.30\pm0.31)\times10^{-7}$, $e_\perp=(3.9\pm1.0)\times10^{-8}$ and
$e_{\rm forced}=6.83\times10^{-4}$, so the initial slope is $-1.7\times10^{-3}$ per deg\,yr$^{-1}$ and
$\delta g_{\min}=3.11\times10^{-4}$~deg\,yr$^{-1}$ (Fig.~\ref{fig:spin}). Equation~\eqref{eq:geom} explains why $\efree$ has a
minimum, why the minimum is not zero, and why the free vector turns by nearly $180^\circ$ across it; near the minimum its
direction is poorly determined. Two 900-yr N+1 integrations with the inner 1PN term scaled to add
$\delta g=\pm3\times10^{-4}$~deg\,yr$^{-1}$ confirm the scaling to $2$--$6\times10^{-8}$ (table elements, $\Delta=0$).

\begin{figure}[!htbp]
\centering
\includegraphics[width=\columnwidth]{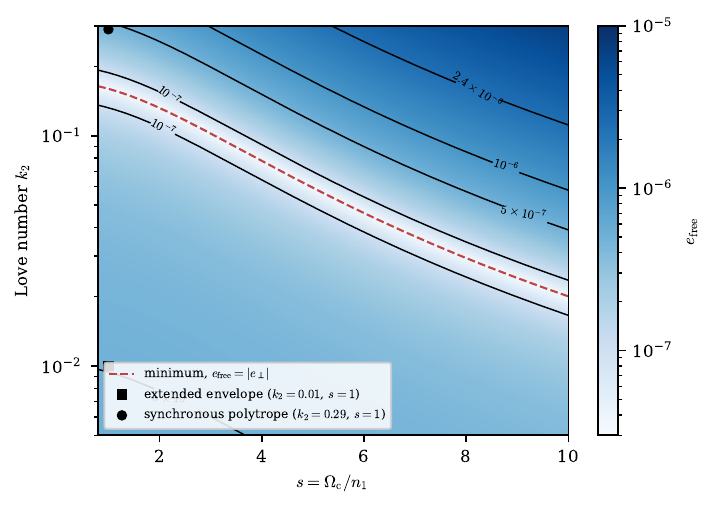}
\caption{PSR J0337+1715: free eccentricity of the mean orbit (Archibald solution, $\hat\Delta$) as a function of the
rotation rate $s=\Omega_{\rm c}/n_1$ and the Love number $k_2$ of the inner white dwarf, from the tidal and rotational apsidal
precession of Eq.~\eqref{eq:tide} ($R_{\rm c}=0.091\,R_\odot$) and Eq.~\eqref{eq:geom}. Contours: $10^{-7}$,
$5\times10^{-7}$, $10^{-6}$ and the Phinney level $2.4\times10^{-6}$; dashed: minimum $\efree=|e_\perp|$, where the free vector
reverses; markers: the extended-envelope model and the synchronous polytrope. This is a sensitivity analysis; the data do
not constrain $k_2$ or $s$.}
\label{fig:k2s}
\end{figure}

\paragraph{Dependence on the structure and rotation of the white dwarf.} For the extended-envelope model
$\efree=5.0\times10^{-7}$; for the synchronous polytrope, $4.3\times10^{-7}$, and for the rates of
\citet{LuanGoldreich2014}, $5.1\times10^{-7}$, both with the vector reversed (Table~\ref{tab:wd}). A limit $e_{\rm lim}$ is
exceeded, after the minimum, for $\delta g>\delta g_{\rm crit}=DX/(e_{\rm forced}-X)$ with
$X=(e_{\rm lim}^2-e_\perp^2)^{1/2}-e_\parallel$; for $e_{\rm lim}=10^{-6}$, $\delta g_{\rm crit}=9.0\times10^{-4}$~deg\,yr$^{-1}$. For
$k_2=0.29$ this corresponds to $s_{\rm crit}=\{15[\delta g_{\rm crit}/\delta g_{\rm tide}-1]/(1+m_{\rm c}/m_{\rm p})\}^{1/2}=3.1$
(3.3 with the rotational term of \citet{LuanGoldreich2014}); the Phinney level ($2.4\times10^{-6}$) is exceeded for $s>5.5$,
and the adopted prograde sensitivity range, $0\le\delta g\le7\times10^{-4}$~deg\,yr$^{-1}$, is left at $s=2.1$. The critical rotation rate
also depends sensitively on the radius through the $R_{\rm c}^5$ dependence: varying $R_{\rm c}$ from 0.086 to
$0.096\,R_\odot$ changes $s_{\rm crit}$ from 4.1 to 2.0 (and $\efree$ of the synchronous polytrope from $2.0$ to
$7.2\times10^{-7}$), so the nominal $s_{\rm crit}=3.1$ applies to the adopted radius. For $0.01\le k_2\le0.03$ and $1\le s\le10$, $\efree$ remains below about $5\times10^{-7}$. The minimum lies within this
rotation range only for sufficiently large $k_2$: it is reached at $s\simeq14.6$, 10.0 and 7.9 for $k_2=0.01$, 0.02 and 0.03. Figure~\ref{fig:k2s} shows $\efree$ over the $(s,k_2)$ plane as a sensitivity analysis; the data do not
measure $k_2$ or $s$.

\begin{table*}[!htbp]
\centering\small
\caption{PSR J0337+1715: additional apsidal precession of the inner orbit for different models of the inner white
dwarf ($R_{\rm c}=0.091\,R_\odot$; rotational term with the finite mass ratio, Eq.~\eqref{eq:tide}) and spins
($s=\Omega_{\rm c}/n_1$; $s=1$: synchronous), the shift of the free eccentricity vector ($1.7\times10^{-3}\,\delta g$) and the
resulting $\efree$ (Archibald solution, $\hat\Delta$). LG14: rates of \citet{LuanGoldreich2014}, for comparison. The last row
is a sensitivity test, not a physical rotation model.}
\label{tab:wd}
\resizebox{\textwidth}{!}{%
\begin{tabular}{llccc}
\toprule
Effect & Assumption & $\delta g$ (deg\,yr$^{-1}$) & $|\Delta\bm e_{\rm free}|$ & $\efree$\\
\midrule
none & --- & 0 & 0 & $5.3\times10^{-7}$\\
\multicolumn{5}{l}{\emph{Tidal and rotational deformation} [Eq.~\eqref{eq:tide}]}\\
tides + $J_2$ & $k_2=0.01$ (extended envelope), $s=1$ & $+1.9\times10^{-5}$ & $3\times10^{-8}$ & $5.0\times10^{-7}$\\
tides + $J_2$ & $k_2=0.01$, $s=10$ & $+1.6\times10^{-4}$ & $2.6\times10^{-7}$ & $2.7\times10^{-7}$\\
tides + $J_2$ & $k_2=0.29$ ($n=1.5$ polytrope), $s=1$ & $+5.6\times10^{-4}$ & $9.6\times10^{-7}$ & $4.3\times10^{-7}$ (reversed)\\
tides + $J_2$ & $k_2=0.29$, $s=2$ & $+6.8\times10^{-4}$ & $1.2\times10^{-6}$ & $6.3\times10^{-7}$ (reversed)\\
tides + $J_2$ & $k_2=0.29$, $s=3$ & $+8.8\times10^{-4}$ & $1.5\times10^{-6}$ & $9.7\times10^{-7}$ (reversed)\\
tides + $J_2$ & $k_2=0.29$, $s=5$ & $+1.5\times10^{-3}$ & $2.6\times10^{-6}$ & $2.0\times10^{-6}$ (reversed)\\
tides + $J_2$ & $k_2=0.29$, $s=10$ & $+4.5\times10^{-3}$ & $7.6\times10^{-6}$ & $7.0\times10^{-6}$ (reversed)\\
tides + $J_2$ & LG14 rates ($k_2=0.29$, $s=1$) & $+6.08\times10^{-4}$ & $1.03\times10^{-6}$ & $5.1\times10^{-7}$ (reversed)\\
\multicolumn{5}{l}{\emph{Spin--orbit coupling}}\\
pulsar & $I=10^{45}$~g\,cm$^2$ & $|\delta g|\le2\times10^{-5}$ & $\le3\times10^{-8}$ & $(5.0$--$5.6)\times10^{-7}$\\
white dwarf & synchronous & $|\delta g|\le3\times10^{-6}$ & $\le5\times10^{-9}$ & $5.3\times10^{-7}$\\
\multicolumn{5}{l}{\emph{Extreme sensitivity test}}\\
orbital-plane scale & \citet{Archibald2018}, 1-min spin & $|\delta g|\le3\times10^{-4}$ & $\le5\times10^{-7}$ & $(0.4$--$10.4)\times10^{-7}$\\
\bottomrule
\end{tabular}}
\end{table*}

\paragraph{Other systematics.} The number of filter passes, the length of the outer window (1--3 periods), N+1 instead of
EIH and the mutual inclination change $\efree$ by $\le2\times10^{-8}$ (Table~\ref{tab:err}). Two systematics are larger.
The two published solutions give $5.3\times10^{-7}$ and $1.96\times10^{-6}$ by the same method, because their elements at
the same epoch differ, e.g.\ by $2.7\times10^{-6}$ in $\epsilon_{1,1}$, well beyond the formal uncertainty of the Archibald
solution; this reflects the shorter data span and different modeling of \citet{Ransom2014}. Interpreting the elements with
Newtonian instead of 1PN dynamics would shift the mean orbit by $1.5\times10^{-6}\simeq3Gm/(c^2a_1)$ (Sec.~\ref{sec:mean}),
and the alternative $t_{\rm asc}$ definition would give $1.7\times10^{-6}$; both are excluded for the Archibald solution
(Sec.~\ref{sec:compare}). Unmodeled long-period timing signals, such as the circum-ternary planet proposed by
\citet{Voisin2025}, are not included. Since the contributions in Table~\ref{tab:err} mix statistical errors, model
differences and upper limits, we do not combine them into a single total.

\paragraph{Sensitivity to additional precession.} We report the effect of unmodeled
precession separately from the statistical error in Eq.~\eqref{eq:efree}. Our reference
extended-envelope model ($k_2=0.01$, nearly synchronous rotation, including spin--orbit
terms) allows $|\delta g|\le5\times10^{-5}$~deg\,yr$^{-1}$. The maximum shift is
three statistical standard deviations,
\begin{equation}
  \efree=(5.3\pm0.3_{\rm stat})\times10^{-7},\qquad |\delta\efree|_{\rm aps}\le0.9\times10^{-7} ;
\end{equation}
for synchronous rotation and $k_2\le0.03$, the bound on the shift rises to $1.4\times10^{-7}$.
Adding the reference shift linearly to the statistical 95\% limit gives $6.7\times10^{-7}$,
or $7.4\times10^{-7}$ with the PPN-marginalized covariance. These bounds assume the stated
precession range and conversion of timing elements to initial conditions. They do not
include all systematic uncertainties.

Both timing solutions give $\efree\lesssim2\times10^{-6}$ for the reference model.
Without additional precession their free amplitudes are 0.08--0.29\% of the forced amplitude.
For the Archibald solution, $\efree\le6.6\times10^{-7}$ over
$0\le\delta g\le7\times10^{-4}$~deg\,yr$^{-1}$ and $\efree\lesssim10^{-6}$ for
$|\delta g|\le3\times10^{-4}$~deg\,yr$^{-1}$ of either sign.

At the adopted radius the polytrope leaves the prograde range at $s\simeq2.1$,
crosses $\efree=10^{-6}$ at $s\simeq3.1$, and reaches the Phinney level at $s\simeq5.5$.
The threshold for $10^{-6}$ ranges from 2.0 to 4.1 as the radius varies
(Table~\ref{tab:wd}). The structure and rotation of the white dwarf thus dominate
the astrophysical uncertainty.

\begin{table*}[!htbp]
\centering\small
\caption{Contributions to the free eccentricity of PSR J0337+1715 (Archibald solution), by type.}
\label{tab:err}
\resizebox{\textwidth}{!}{%
\begin{tabular}{llc}
\toprule
Type & Source & $\Delta\efree$\\
\midrule
statistical & published derivatives, $\hat\Delta$ in dynamics, GR (Table~\ref{tab:covmodels}) & $3\times10^{-8}$ (68 percent)\\
            & other covariance models (reconstruction; PPN marginalized) & $(3.5$--$7.5)\times10^{-8}$\\
            & independent errors (correlations ignored) & $2.9\times10^{-7}$\\
SEP         & conditioning on $\Delta=0$ (published derivatives; reconstruction) & $2\times10^{-9}$; $(0.3$--$1.2)\times10^{-7}$\\
            & simulated scatter of $\Delta$ ($7.4\times10^{-7}$) & no change\\
            & $\Delta=0$ in dynamics at fixed elements (change of the vector, $|\Delta\bm e_{\rm free}|$) & $1.1\times10^{-6}$ (excluded)\\
numerical   & filter passes; outer window length & $\le1\times10^{-9}$; $2\times10^{-9}$\\
dynamical   & N+1 instead of EIH & $2\times10^{-8}$\\
            & mutual inclination $1.4\times10^{-3}$ deg & $<10^{-11}$\\
            & local estimator vs 900-yr EIH (adopted initial conditions) & $\le1\times10^{-8}$\\
white dwarf & tides, $k_2=0.01$ ($1.8\times10^{-5}$ deg\,yr$^{-1}$; Table~\ref{tab:wd}) & $3\times10^{-8}$\\
            & tides + $J_2$, $n=1.5$ polytrope or LG14 ($\simeq6\times10^{-4}$ deg\,yr$^{-1}$) & $\sim1\times10^{-6}$ (vector); $\efree=(4$--$5)\times10^{-7}$\\
spin        & pulsar spin--orbit ($\le2\times10^{-5}$ deg\,yr$^{-1}$) & $\le3\times10^{-8}$\\
            & orbital-plane precession scale ($3\times10^{-4}$ deg\,yr$^{-1}$) & $\le5\times10^{-7}$\\
solution    & table instead of primary-fit elements & $6\times10^{-8}$\\
            & \citet{Ransom2014} instead of \citet{Archibald2018} & $1.4\times10^{-6}$\\
convention  & Newtonian instead of 1PN mapping (mean-orbit shift) & $1.5\times10^{-6}$ (excluded)\\
            & other $t_{\rm asc}$ reading ($\efree$ would be $1.7\times10^{-6}$) & excluded\\
not evaluated & long-period timing noise, planet \cite{Voisin2025} & ---\\
\bottomrule
\end{tabular}}
\end{table*}

\begin{table*}[!htbp]
\centering\small
\caption{Comparison of the timing solution of \citet{Archibald2018}, propagated to MJD~56492
(EIH, inner-orbit mean), with that of \citet{Voisin2020} for
the primary-fit elements with $\hat\Delta$ (C) and the fully GR-conditioned elements with $\Delta=0$ (D). Prediction
uncertainties from the published-derivative covariance; normalized residuals use the quadrature sum with Voisin's
errors.}
\label{tab:av}
\resizebox{\textwidth}{!}{%
\begin{tabular}{lccccccc}
\toprule
Quantity & \citet{Voisin2020} & C: propagated & residual & $/\sigma_{\rm tot}$ & D: propagated & residual & $/\sigma_{\rm tot}$\\
\midrule
$t_{\rm asc,O}$ (MJD) & $56230.19511\pm0.00041$ & $56230.19595\pm0.00008$ & $-8.4\times10^{-4}$ & $-2.0$ & $56230.19547$ & $-3.6\times10^{-4}$ & $-0.9$\\
$\epsilon_{1,{\rm O}}$ & $0.03511431\pm0.00000076$ & $0.03511562\pm0.00000015$ & $-1.31\times10^{-6}$ & $-1.7$ & $0.03511475$ & $-4.4\times10^{-7}$ & $-0.6$\\
$\epsilon_{2,{\rm O}}$ & $-0.00352480\pm0.00000024$ & $-0.00352585\pm0.00000005$ & $+1.05\times10^{-6}$ & $+4.3$ & $-0.00352557$ & $+7.7\times10^{-7}$ & $+3.2$\\
$\omega_{\rm O}$ (deg) & $95.73219\pm0.00027$ & $95.73368\pm0.00005$ & $-1.5\times10^{-3}$ & $-5.4$ & $95.73337$ & $-1.2\times10^{-3}$ & $-4.4$\\
$P_{\rm O}$ (d) & $327.25539\pm0.00051$ & $327.25441\pm0.00010$ & $+9.8\times10^{-4}$ & $+1.9$ & $327.25501$ & $+3.8\times10^{-4}$ & $+0.8$\\
\bottomrule
\end{tabular}}
\end{table*}

\subsection{Comparison with independent timing solutions}\label{sec:compare}
We test the conversion of orbital elements against an independent timing solution.
The solution of \citet{Voisin2020} uses a separate data set and a different reference epoch, MJD~56492
(Table~\ref{tab:data}). We propagated the Archibald solution to that epoch with the EIH equations and
averaged the outer elements over the inner orbit. Table~\ref{tab:av} compares these
predictions with Table~2 of \citet{Voisin2020}.

\emph{Definition of $t_{\rm asc}$.} Reading Archibald's $t_{\rm asc}$ as the passage through the ascending node, the
predicted outer $t_{\rm asc}$ in Voisin's definition $t_p-\omega P/2\pi$ agrees with the published value to
$2.7\times10^{-4}$~d ($0.6\sigma$; table elements with $\Delta=0$) and to $\le8.4\times10^{-4}$~d ($\le2\sigma$) for the adopted
initial conditions (Table~\ref{tab:av}). Reading it as $t_p-\omega P/2\pi$ instead gives a value 3.67~d
($=2e_2\sin\omega_2\,P_2/2\pi$) away. This fixes the convention used throughout (Appendix~\ref{app:ic}).

\emph{Outer elements.} Between the two epochs the outer elements change by $\Delta\epsilon_{1,{\rm O}}=-7.16\times10^{-5}$,
$\Delta\epsilon_{2,{\rm O}}=-6.17\times10^{-5}$ and $\Delta\omega_{\rm O}=+0.1110^\circ$, mostly periodically.
Table~\ref{tab:av} compares Voisin's values with the predictions from the two adopted initial conditions (C: primary-fit
elements with $\hat\Delta$; D: fully GR-conditioned elements with $\Delta=0$), with prediction uncertainties from the
published-derivative covariance; through the $\Delta$ mode these are much smaller than for independent errors, and for D
negligible. $t_{\rm asc,O}$, $\epsilon_{1,{\rm O}}$ and $P_{\rm O}$ agree within $2\sigma$ (C) and $1\sigma$ (D), whereas
$\epsilon_{2,{\rm O}}$ and $\omega_{\rm O}$ differ by $4.3\sigma$ and $5.4\sigma$ (C) or $3.2\sigma$ and $4.4\sigma$ (D). These two
residuals express a single discrepancy: $\delta\omega=(\epsilon_2\delta\epsilon_1-\epsilon_1\delta\epsilon_2)/e^2$ reproduces the
residual in $\omega_{\rm O}$. Ignoring the SEP parameter (table elements, $\Delta=0$) would give $1.75\times10^{-6}$ in
$\epsilon_{2,{\rm O}}$ ($5.9\sigma$ with independent errors), so a consistent treatment of $\Delta$ removes about half of the
discrepancy. The joint $\chi^2$ of $t_{\rm asc,O}$, $\epsilon_{1,{\rm O}}$, $\epsilon_{2,{\rm O}}$ and $P_{\rm O}$ is 26.5 (C) and
12.0 (D) for 4 degrees of freedom ($p=2.5\times10^{-5}$ and 0.017), a formal consistency test because only Voisin's
marginal errors are available.

The masses (Voisin's, or a 1 percent change), the mutual inclination, the TCB--TDB difference and N versus N+1 versus EIH
change the prediction by $\lesssim1\sigma$. The definition of the published elements matters at this level: our
predictions are inner-orbit means, and the osculating outer elements vary within one inner orbit with half-widths of
$7.8\times10^{-7}$ in $\epsilon_{2,{\rm O}}$ and $1.2\times10^{-3}$~deg in $\omega_{\rm O}$ ($3.3\sigma_{\rm V}$ and
$4.4\sigma_{\rm V}$). The remaining discrepancy is therefore comparable to the difference between osculating and mean
elements at an unspecified inner phase. Other candidates are the post-Keplerian definitions of the elements and
differences between the two timing models (\citet{Voisin2020} report a 2.4--2.9$\sigma$ tension in the masses); we cannot
identify the cause with the published information.

\emph{Inner elements.} Within one inner orbit the osculating inner elements oscillate with half-widths
$7.6\times10^{-6}$ in $\epsilon_{1,{\rm I}}$, $1.45\times10^{-5}$ in $\epsilon_{2,{\rm I}}$, $1.7\times10^{-5}$~d in
$P_{\rm I}$ and $8.4\times10^{-6}$~lt-s in $x_{\rm I}$. All four published values lie inside this band. A test at the
level of the quoted errors requires the exact instant and the post-Keplerian mapping \cite{DamourDeruelle1986} that
define them.
\section{Timing forecasts for PSR J0435+3233}\label{sec:forecast}

We ask whether timing can separate octupole forcing from relativistic precession.
We use SA-QO to forecast two amplitudes. The parameter $\kappa$ multiplies the inner
1PN advance and $\lambda$ multiplies the Newtonian octupole. The reference model has
$\kappa=\lambda=1$. We first estimate how precisely timing can determine both amplitudes,
then ask how fixing $\lambda=0$ changes the inferred $\kappa$. Our forecasts use simulated orbital elements. We do not simulate pulse arrival times.
\subsection{Timing observables and observational uncertainties}\label{sec:obs}
We model the timing information on the inner orbit as yearly snapshots
$\bm y_k=(\epsilon_1,\epsilon_2,x)(t_k)$ with uncertainties scaled from the 4.9-yr FAST solution of \citet{Yang2026}
(Sec.~\ref{sec:data}): $\sigma(\epsilon_1)=1.5\times10^{-8}\sqrt{4.9}$, $\sigma(\epsilon_2)=1.4\times10^{-8}
\sqrt{4.9}$ and $\sigma(x)=1.0\times10^{-7}\sqrt{4.9}$~lt-s per year, assuming white timing noise and the present
cadence. As a consistency check, the 997 TOAs of \citet{Freire2026} over 4.9~yr with an rms residual of
$1.49~\mu$s imply, for uniform orbital-phase coverage, $\sigma_\epsilon\simeq2\sqrt2\sigma_{\rm TOA}/(x\sqrt{N_{\rm yr}})=3.7\times10^{-8}$
and $\sigma_x\simeq\sqrt2\sigma_{\rm TOA}/\sqrt{N_{\rm yr}}=1.5\times10^{-7}$~lt-s per year, compared with the adopted
$3.3\times10^{-8}$ and $2.2\times10^{-7}$, respectively. We test the effect of this
difference in Sec.~\ref{sec:robust}.

\paragraph{Time convention.} In case F3 the annual snapshots after MJD~60877 have centers
$t_k=2026.05+k$ and end at $t_k+0.5$~yr. Table~\ref{tab:fisher} and the figures include
all snapshots centered at or before the indicated year $Y$. For example, the F3 data
labeled 2030 end at 2029.55. Table~\ref{tab:robust} instead reports when the expected
significance $S$ reaches a threshold, $T_{n\sigma}=\inf\{T:S(T)\ge n\}$.
We interpolate $S$ linearly between successive snapshot end times. The decimal years
indicate interpolated crossings.

\subsection{Fisher analysis and parameter degeneracies}\label{sec:fisher}
\begin{figure*}[!htbp]
\centering
\includegraphics[width=\textwidth]{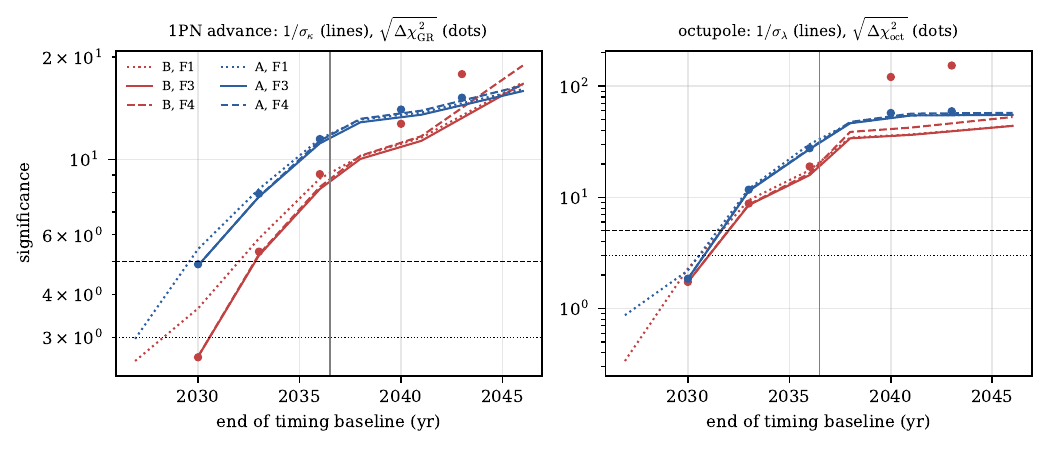}
\caption{PSR J0435+3233: expected significance of the 1PN advance (left) and of the octupole term (right) for cases F1,
F3 and F4 (lines) and $\sqrt{\Delta\chi^2}$ of nonlinear fits to simulated data (dots, case F3). Dotted and dashed:
$3\sigma$ and $5\sigma$. The vertical line marks outer periastron.
Years follow the convention of Table~\ref{tab:fisher}.}
\label{fig:fisher}
\end{figure*}

The parameters are $\bm\theta=(\kappa,\lambda,\epsilon_1,\epsilon_2,x$ at MJD~59997.5$,m_{\rm p},m_3,i_1,\Omega_1,i_2,
P_2,e_2,\omega_2,T_{0,2})$. In the full model, $\kappa$ and $\lambda$ are varied simultaneously and are allowed to take either sign. $\Omega_2$ is fixed because a common
rotation about the line of sight is unobservable, and $m_{\rm c}$ follows from the mass function
$f=(m_{\rm c}\sin i_1)^3/(m_{\rm p}+m_{\rm c})^2=0.0085233\,M_\odot$. The Fisher matrix is
\begin{equation}
  \begin{gathered}
  F_{ij}=\sum_k\frac{\partial\bm y_k^{\rm T}}{\partial\theta_i}\,\mathsf C_k^{-1}\,\frac{\partial\bm y_k}{\partial\theta_j}
  +\bigl(\mathsf C_{\rm prior}^{-1}\bigr)_{ij},\\
  \sigma_\kappa=\sqrt{(F^{-1})_{\kappa\kappa}},\quad \sigma_\lambda=\sqrt{(F^{-1})_{\lambda\lambda}},
  \end{gathered}
  \label{eq:fisher}
\end{equation}
where we use central differences for the derivatives and diagonal $\mathsf C_k$ in the
baseline forecast. Table~\ref{tab:cases} defines four cases. Table~\ref{tab:fisher}
and Fig.~\ref{fig:fisher} summarize the results.

Allowing $P_2$, $e_2$, $\omega_2$, and $T_{0,2}$ to vary within their published
errors (F2 versus F1) changes the significances by less than 1\%. Case F3 uses the
existing timing solution as a prior and includes only subsequent snapshots. Avoiding
double counting delays the $5\sigma$ crossing for the 1PN advance in solution B by
about a year, to 2032.3. We adopt F3 as the baseline.

We approximate the prior covariance by a diagonal matrix constructed from the published marginal uncertainties. This
approximation neglects correlations among the parameters of the existing timing solution and introduces an additional
uncertainty in the forecast detection epochs. To estimate it, we added correlations $\rho=\pm0.5$ and $\pm0.8$ to the pairs
$(m_3,i_2)$, $(m_{\rm p},i_1)$, $(e_2,T_{0,2})$ and $(\omega_2,T_{0,2})$, one pair at a time, and $\rho=\pm0.5$ to all four
together, keeping the prior covariance positive definite. The $5\sigma$ epochs change by at most 0.14~yr, and the expected
significances through 2036 by at most 10\%. The outer-orbit pairs have no visible effect. After periastron the
mass--inclination correlations matter more: by 2046 the octupole significance in solution B ranges from 40 to $64\sigma$
(baseline $43.9\sigma$), mainly through $(m_3,i_2)$, and that of the 1PN advance from 16 to $20\sigma$ ($16.7\sigma$). The
late-time forecasts therefore depend on the correlations of the published solution, which are not available.

For solution B, adding the tertiary-mass constraint of \citet{Wang2026} (F4) reduces $\sigma_\lambda$
by 12--17\% after periastron. Although their stellar mass estimate is derived independently of the radio timing
measurements, both analyses use Gaia information. The two constraints may therefore be statistically correlated.
The stellar mass estimate also depends on the adopted evolutionary models and on the assumption that the tertiary
dominates the Gaia $G$-band flux; their gravity-based and mass--luminosity estimates, $0.87^{+0.55}_{-0.34}$ and
$1.16\pm0.08\,M_\odot$, illustrate this model dependence. We consequently regard F4 as an illustrative estimate of
the potential improvement from an external mass constraint.
We also tested Gaussian widths of $0.014\,M_\odot$ (matching the variance of a uniform
distribution over $1.10$--$1.15\,M_\odot$) and $0.05\,M_\odot$. These changes affect
the 1PN and octupole significances by at most 2\% and 5\%, respectively.

\begin{table*}[!htbp]
\centering\small
\caption{PSR J0435+3233: cases of the Fisher analysis.}
\label{tab:cases}
\resizebox{\textwidth}{!}{%
\begin{tabular}{lll}
\toprule
Case & Data & Priors\\
\midrule
F1 & from MJD~59101 & \citet{Yang2026} on $m_{\rm p}$, $m_3$, $i_1$, $i_2$; outer orbit fixed\\
F2 & from MJD~59101 & as F1, with $P_2$, $e_2$, $\omega_2$, $T_{0,2}$ free with their published errors\\
F3 & after MJD~60877 only & published solution (incl.\ $\epsilon_{1,2}$, $x$ at the epoch, outer elements); no double counting\\
F4 & after MJD~60877 only & F3 + $m_3=1.125\pm0.025\,M_\odot$ (illustrating the range 1.10--1.15\,$M_\odot$ of Ref.~\cite{Wang2026})\\
\bottomrule
\end{tabular}}
\end{table*}

\begin{table*}[!htbp]
\centering\small
\caption{PSR J0435+3233: expected significance $1/\sigma_\kappa$ of the 1PN advance and $1/\sigma_\lambda$ of the octupole
term (Fisher), and the correlation coefficient $r_{\kappa\lambda}$, for case F3 (F1 in parentheses). The year $Y$
refers to the snapshot-center convention defined in Sec.~\ref{sec:obs}. Numerical estimates in the text use the
unrounded Fisher-matrix results.}
\label{tab:fisher}
\begin{tabular}{lcccccc}
\toprule
 & \multicolumn{3}{c}{solution B} & \multicolumn{3}{c}{solution A}\\
Data to $Y$ & $1/\sigma_\kappa$ & $1/\sigma_\lambda$ & $r_{\kappa\lambda}$ & $1/\sigma_\kappa$ & $1/\sigma_\lambda$ & $r_{\kappa\lambda}$\\
\midrule
2030 & 2.6 (3.6) & 1.7 (2.3) & $-0.86$ & 4.9 (5.4) & 1.8 (2.2) & $-0.05$\\
2033 & 5.2 (5.9) & 8.5 (9.4) & $-0.76$ & 7.8 (8.2) & 11.4 (11.9) & $-0.06$\\
2036 & 8.2 (8.8) & 15.9 (17.6) & $-0.65$ & 11.1 (11.5) & 27.1 (30.1) & $+0.12$\\
2041 & 11.3 (11.6) & 36.5 (36.8) & $-0.49$ & 13.5 (13.7) & 54.5 (54.8) & $+0.44$\\
2046 & 16.7 (16.8) & 43.9 (44.1) & $-0.18$ & 15.9 (16.1) & 55.2 (55.3) & $+0.57$\\
\bottomrule
\end{tabular}
\end{table*}

\subsection{Joint constraints on \texorpdfstring{$\kappa$ and $\lambda$}{kappa and lambda}}
\begin{figure*}[!htbp]
\centering
\includegraphics[width=\textwidth]{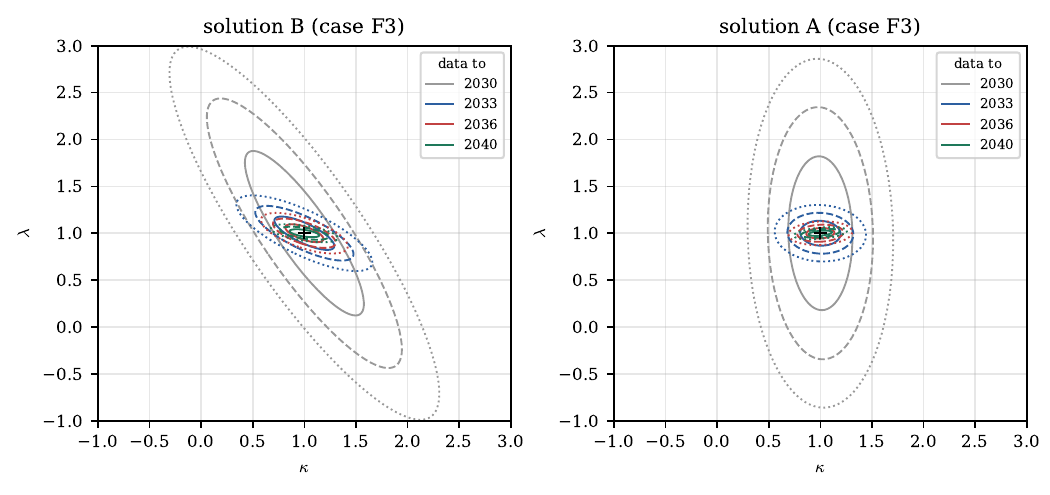}
\caption{PSR J0435+3233: 68, 95 and 99.7 percent Fisher regions of $(\kappa,\lambda)$ for data up to 2030, 2033, 2036 and
2040 (case F3). Years follow the convention of Table~\ref{tab:fisher}.}
\label{fig:kl}
\end{figure*}

In solution B, $\kappa$ and $\lambda$ are strongly anticorrelated before the periastron passage
($r_{\kappa\lambda}=-0.86$ in 2030, $-0.65$ in 2036), because both rotate the eccentricity vector in the same sense while
the tidal field is weak; in solution A they are nearly independent. Figure~\ref{fig:kl} shows the 68, 95 and 99.7 percent
regions; by 2033 both parameters are determined to better than 20 percent in both solutions.

\subsection{Systematic errors from neglecting octupole forcing}
\begin{figure}[!htbp]
\centering
\includegraphics[width=\columnwidth]{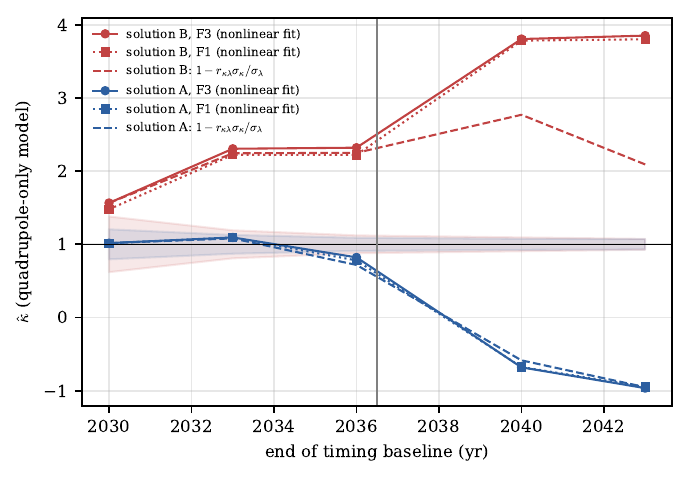}
\caption{PSR J0435+3233: 1PN amplitude $\hat\kappa$ obtained with the quadrupole-only model from octupole-containing
simulated data, cases F3 (solid) and F1 (dotted); dashed: linear prediction Eq.~\eqref{eq:bias}; shaded: $\pm\sigma_\kappa$ of the
full model (case F3). For solution B in 2040 we show the fit with the lowest $\chi^2$
among several starting points (Appendix~\ref{app:stat}). Years follow Table~\ref{tab:fisher}.}
\label{fig:bias}
\end{figure}

What would a timing analysis infer if it omitted the octupole?
We generate data with $\kappa=\lambda=1$, set $\lambda=0$ in the fit, and
reoptimize the remaining parameters. The resulting estimate $\hat\kappa_{\rm Q}$
depends strongly on the orbital geometry (Fig.~\ref{fig:bias}).

\paragraph{Bias in the fitted amplitude.} In a local Gaussian approximation,
conditioning on $\lambda=0$ shifts the estimate of $\kappa$ by
\begin{equation}
  \hat\kappa_{\rm Q}-1\simeq-r_{\kappa\lambda}\frac{\sigma_\kappa}{\sigma_\lambda},\qquad
  \frac{\hat\kappa_{\rm Q}-1}{\sigma_\kappa}\simeq-\frac{r_{\kappa\lambda}}{\sigma_\lambda},
  \label{eq:bias}
\end{equation}
Here $\sigma_\kappa$ is the marginalized uncertainty with both amplitudes free.
The sign of the bias follows from the sign of $-r_{\kappa\lambda}$, and its magnitude
in units of $\sigma_\kappa$ is $|r_{\kappa\lambda}|/\sigma_\lambda$.

For solution B, Eq.~\eqref{eq:bias} predicts $\hat\kappa_{\rm Q}=1.57$, 2.24,
and 2.25 for 2030, 2033, and 2036. The nonlinear fits give 1.57, 2.31, and 2.32.
For A, the corresponding predictions are 1.02, 1.08, and 0.72, compared with 1.02,
1.09, and 0.82. The change in sign of the correlation in A reverses the bias.
By 2040 and 2043, the estimates reach $-0.68$ and $-0.97$ in A and 3.81 and 3.85 in B
(case F3, Appendix~\ref{app:stat}). Negative values compensate for the missing forcing
and have no interpretation as a physical retrograde 1PN precession. In B the linear
prediction for 2040 is only 2.77. After periastron, linear shifts of the fitted
parameters can no longer reproduce the octupole response.

\paragraph{Apparent departure from GR.} A quadrupole-only fit also reports a smaller
formal uncertainty. In the same Gaussian approximation,
$\sigma_{\kappa|\lambda}=\sigma_\kappa(1-r_{\kappa\lambda}^2)^{1/2}$, so that
\begin{equation}
  \frac{|\hat\kappa_{\rm Q}-1|}{\sigma_{\kappa|\lambda}}\simeq\frac{|r_{\kappa\lambda}|}{(1-r_{\kappa\lambda}^2)^{1/2}}\,
  \frac{1}{\sigma_\lambda}.
  \label{eq:biascond}
\end{equation}
The apparent significance in Eq.~\eqref{eq:biascond} exceeds the expected octupole
significance $1/\sigma_\lambda$ when $|r_{\kappa\lambda}|>1/\sqrt2$.
Solution B satisfies this criterion in 2030 and 2033, but no longer in 2036
(Table~\ref{tab:fisher}). In 2033 the nonlinear shift $\hat\kappa_{\rm Q}-1=1.31$
amounts to $6.8\sigma_\kappa$ or $10.5\sigma_{\kappa|\lambda}$. The purely linear
predictions are 6.5 and 10.0 in the respective units.

\paragraph{Direct comparison of fits.} Within the quadrupole-only model we compare
the GR value of the advance with the best-fitting amplitude,
\begin{equation}
  \Delta\chi^2_{\rm app}=\chi^2_{\min}(\kappa=1,\lambda=0)-\chi^2_{\min}(\kappa\ {\rm free},\lambda=0),
  \label{eq:dchiapp}
\end{equation}
reoptimizing all other parameters in each fit. We report the nominal significance
of the apparent departure from GR as $\sqrt{\Delta\chi^2_{\rm app}}$ from Eq.~\eqref{eq:dchiapp}.
We use noise-free F3 data from the
full model and three starting points. A separate comparison, $\Delta\chi^2_{\rm oct}$,
asks how much the fit improves when we restore the octupole and keep $\kappa$ free.

\begin{table}[!htbp]
\caption{PSR J0435+3233, solution B (F3). The first two numerical columns give the
linear prediction from Eq.~\eqref{eq:biascond} and the nonlinear shift
$|\hat\kappa_{\rm Q}-1|/\sigma_{\kappa|\lambda}$ using the conditional Fisher error.
The last two columns compare the direct fits within the quadrupole model and the
gain from restoring the octupole. Years follow Table~\ref{tab:fisher}.}
\label{tab:apparent}
\begin{ruledtabular}
\begin{tabular}{ccccc}
Data to $Y$ & Linear & Shift & $\sqrt{\Delta\chi^2_{\rm app}}$ & $\sqrt{\Delta\chi^2_{\rm oct}}$\\
\hline
2030 & 2.9 & 2.9 & 2.96 & 1.7\\
2033 & 10.0 & 10.5 & 10.8 & 8.8\\
2036 & 13.4 & 14.1 & 15.0 & 19\\
\end{tabular}
\end{ruledtabular}
\end{table}

Table~\ref{tab:apparent} shows why the distinction matters. In 2030 the shift is
only $1.5\sigma_\kappa$ in the full model's units, yet the quadrupole-only fit gives
a nominal $2.96\sigma$ departure from GR. The expected significance of the missing
octupole is only $1.7\sigma$. By 2033 the bias exceeds $5\sigma_\kappa$ and the
omission itself is evident. The quoted significances characterize the expected mismatch between the models for noise-free synthetic data.
They do not directly specify the false-positive probability in a particular realization of the timing noise, which
would require Monte Carlo simulations with the adopted timing model.

\subsection{Checks on the forecasts}\label{sec:nonlin}
\paragraph{Nonlinear fits.} We test the Fisher approximation by removing each signal
in turn from the fit to noise-free data. We compute
$\Delta\chi^2_{\rm GR}=\chi^2_{\min}(\kappa=0)-\chi^2_{\min}(\kappa\ {\rm free})$
and $\Delta\chi^2_{\rm oct}=\chi^2_{\min}(\lambda=0)-\chi^2_{\min}(\lambda\ {\rm free})$,
reoptimizing all other parameters under each hypothesis (Appendix~\ref{app:stat}).
In solution B, $\sqrt{\Delta\chi^2_{\rm GR}}$ agrees with $1/\sigma_\kappa$ to within
3\% through 2033. The values diverge later, reaching 9.05 versus 8.18 in 2036 and
17.8 versus 13.5 in 2043. The discrepancy is larger for the octupole (121 versus
36 in 2040). In these examples the local Fisher approximation underestimates the
separation of the full and restricted models at long baselines.

\paragraph{Noise realizations.} For 20 realizations through 2036 (solution B, F3),
we obtain $\kappa=0.999\pm0.105$ and $\lambda=0.998\pm0.065$. The scatter is
consistent with the Fisher errors of 0.122 and 0.063. The mean $\chi^2$ rises from
27.5 in the full model to 378 when we omit the octupole.

\paragraph{Annual averaging.} Each simulated snapshot represents the orbit at
the center of the annual window. Near periastron, the annual mean differs from the central value by up to
$0.9\sigma$ in the eccentricity components for B ($1.4\sigma$ for A) and by
$\sim40\sigma$ in $x$, which changes rapidly as the orbital plane tilts.
A fit to annual means must model this averaging. An alternative is to fit the TOAs directly.

The derivatives of the observables depend much less on the averaging than does $x$
itself. When we average both the model and the snapshots, the forecast significances
change by at most 1\% through 2036 and 3\% in 2041. Using the central value to fit
annual means could still bias the inferred parameters. Simulating TOAs with power-law
red noise lies beyond the present analysis.

\subsection{Dependence on the observing conditions}\label{sec:robust}
\paragraph{Noise and cadence.} Table~\ref{tab:robust} gives the $3\sigma$ and $5\sigma$
crossings for F3. We increase the errors by factors of 1.5 and 2 (S1, S2), halve
the cadence (S3), or allow correlations of $\pm0.5$ between snapshot quantities (S4).
Case S5 introduces year-to-year correlations $C_{kl}\propto0.5^{|k-l|}$ using an
illustrative AR(1) process. This test does not model a power-law red-noise spectrum.
Case S7 uses the TOA-based errors of Sec.~\ref{sec:obs}.

Across these tests the $5\sigma$ crossing for the 1PN advance shifts from 2032.3 to as late as 2035.3
in B and from 2029.7 to as late as 2032.5 in A. The octupole reaches $5\sigma$ by 2033 in
every case. The timing of these crossings is sensitive to the assumed noise at
the level of 1--3~yr, provided no additional long-period signal is present.

\paragraph{Additional observations.} Quadrupling the cadence in 2034--2038 (S6)
leaves the crossings unchanged because they occur earlier. For solution B, however,
the significance through 2038 rises from $10.0$ to $11.3\sigma$ for the 1PN advance
and from $34.0$ to $41.7\sigma$ for the octupole (Table~\ref{tab:fisher} time convention).

\paragraph{Fixed observing budget.} We next redistribute the same number of
observations over the $N=20$ annual snapshots through 2046 (Table~\ref{tab:budget}).
Each covariance becomes $\mathsf C_k/w_k$, with $\sum_k w_k=N$. We increase the
cadence by a factor $q=2.5$ in a four-year window and reduce it elsewhere to
$w=(N-4q)/(N-4)=0.625$. The cumulative exposure varies before 2046. Through 2033 it
amounts to 7.0 snapshot equivalents for uniform coverage, 6.2 for the window starting
in 2032, and 4.4 for either later window.

Uniform sampling reaches $5\sigma$ at least as early as any other schedule.
Reduced coverage before the window delays the octupole crossing by 0.3--0.5~yr
and the 1PN crossing by up to 0.9~yr in B or 0.8~yr in A. The 2032--2036 window
leaves the 1PN crossing in B unchanged and gives the highest significances for
both signals through 2033.

By 2046, the 2034--2038 and 2036--2040 windows in B reduce the uncertainty in
$\lambda$ by about 6\% ($46.8\sigma$ versus $43.9\sigma$). They increase the
uncertainty in $\kappa$ by 7--9\% ($15.4$--$15.5\sigma$ versus $16.7\sigma$).
In A, concentrating observations in 2034--2038 reduces both uncertainties, by
6\% for $\kappa$ and 17\% for $\lambda$. The 2036--2040 window reduces the
uncertainty in $\lambda$ by 20\%.

\begin{table*}[!htbp]
\centering\small
\caption{PSR J0435+3233: epochs (end of data, yr) at which the expected significance of the 1PN advance (GR) and of the
octupole term reaches $3\sigma$ and $5\sigma$ (case F3), for modified observing conditions. ``$\le$'': already reached with
the first two years of new data.}
\label{tab:robust}
\resizebox{\textwidth}{!}{%
\begin{tabular}{lcccccccc}
\toprule
 & \multicolumn{4}{c}{solution B} & \multicolumn{4}{c}{solution A}\\
Case & GR $3\sigma$ & GR $5\sigma$ & oct $3\sigma$ & oct $5\sigma$ & GR $3\sigma$ & GR $5\sigma$ & oct $3\sigma$ & oct $5\sigma$\\
\midrule
S0 baseline (F3)              & 2030.0 & 2032.3 & 2030.4 & 2031.3 & $\le$2028.6 & 2029.7 & 2030.1 & 2030.8\\
S1 errors $\times1.5$          & 2031.1 & 2034.5 & 2031.0 & 2032.1 & 2028.7 & 2031.1 & 2030.6 & 2031.5\\
S2 errors $\times2$            & 2032.2 & 2035.3 & 2031.6 & 2032.7 & 2029.6 & 2032.5 & 2031.0 & 2032.0\\
S3 half cadence               & 2031.0 & 2033.9 & 2030.9 & 2032.0 & $\le$2028.6 & 2030.9 & 2030.6 & 2031.4\\
S4 correlations $+0.5$         & 2029.9 & 2032.0 & 2030.4 & 2031.3 & $\le$2028.6 & 2030.2 & 2029.7 & 2030.4\\
S4 correlation $-0.5$ ($\epsilon_1,\epsilon_2$) & 2029.6 & 2032.0 & 2030.1 & 2031.0 & $\le$2028.6 & 2029.0 & 2030.3 & 2031.0\\
S5 AR(1), $r=0.5$             & 2030.6 & 2033.7 & 2030.5 & 2031.5 & $\le$2028.6 & 2030.8 & 2030.1 & 2030.9\\
S6 $4\times$ cadence 2034--2038 & 2030.0 & 2032.3 & 2030.4 & 2031.3 & $\le$2028.6 & 2029.7 & 2030.1 & 2030.8\\
S7 TOA-based errors           & 2030.4 & 2032.8 & 2030.6 & 2031.6 & $\le$2028.6 & 2030.2 & 2030.2 & 2031.0\\
\bottomrule
\end{tabular}}
\end{table*}

\begin{table*}[!htbp]
\centering\small
\caption{PSR J0435+3233: expected significances (case F3) for a fixed observing budget up to 2046: uniform coverage
(C0) or the cadence raised by 2.5 in a 4-yr window and lowered to 0.625 elsewhere (C1--C3). Each entry is a pair of
values, $1/\sigma_\kappa$ (1PN advance) and $1/\sigma_\lambda$ (octupole), not a ratio. Data to $Y$ as in
Table~\ref{tab:fisher}. The last column of each solution gives the epochs (end of data) at which the 1PN advance and
the octupole reach $5\sigma$, in the convention of Table~\ref{tab:robust}.}
\label{tab:budget}
\resizebox{\textwidth}{!}{%
\begin{tabular}{lcccccccccc}
\toprule
 & \multicolumn{5}{c}{solution B} & \multicolumn{5}{c}{solution A}\\
Strategy & 2033 & 2038 & 2041 & 2046 & $5\sigma$ epoch & 2033 & 2038 & 2041 & 2046 & $5\sigma$ epoch\\
\midrule
C0 uniform        & 5.2 / 8.5  & 10.0 / 34.0 & 11.3 / 36.5 & 16.7 / 43.9 & 2032.3 / 2031.3 & 7.8 / 11.4 & 12.9 / 46.4 & 13.5 / 54.5 & 15.9 / 55.2 & 2029.7 / 2030.8\\
C1 2032--2036     & 5.4 / 10.0 & 11.0 / 33.2 & 11.7 / 36.4 & 15.5 / 41.5 & 2032.3 / 2031.6 & 8.4 / 14.1 & 14.0 / 51.1 & 14.5 / 56.1 & 16.1 / 57.3 & 2030.5 / 2031.2\\
C2 2034--2038     & 4.5 / 7.0  & 10.6 / 37.7 & 11.4 / 39.0 & 15.5 / 46.8 & 2033.2 / 2031.8 & 6.9 / 9.4  & 14.9 / 57.6 & 15.4 / 64.8 & 16.9 / 66.9 & 2030.5 / 2031.2\\
C3 2036--2040     & 4.5 / 7.0  & 9.6 / 35.2  & 11.2 / 37.8 & 15.4 / 46.8 & 2033.2 / 2031.8 & 6.9 / 9.4  & 13.8 / 53.5 & 14.5 / 68.1 & 16.0 / 68.7 & 2030.5 / 2031.2\\
\bottomrule
\end{tabular}}
\end{table*}

\subsection{Observing priorities near the 2036 periastron}
At the baseline precision and cadence, the nominal $5\sigma$ crossings for the 1PN
advance occur at 2029.7 (A) and 2032.3 (B), and those for the octupole at 2030.8 (A)
and 2031.3 (B). By periastron the expected 1PN significance reaches $8$--$11\sigma$.
The octupole then dominates the eccentricity evolution.

Additional observations near periastron improve both measurements. Reallocating
a fixed budget entails a trade-off in solution B. Uniform coverage reaches both
thresholds at least as early as the other schedules and gives the best final precision
on $\kappa$. Concentrating observations around periastron gives a tighter final
constraint on $\lambda$ (Table~\ref{tab:budget}).

\section{Discussion and observational implications}\label{sec:disc}

\subsection{Formation and tidal evolution of PSR J0337+1715}
\citet{Rafikov2014} interpreted the free eccentricity of $2.6\times10^{-5}$ as imparted at the end of the tidal
evolution of the inner binary (``freeze-out'') and noted that it is still about an order of magnitude above the
fluctuation--dissipation prediction of \citet{Phinney1992}, $\langle e^2\rangle^{1/2}\simeq1.5\times10^{-4}(P_1/100~{\rm d})
=2.4\times10^{-6}$ for $P_1=1.63$~d. Our free eccentricity of the mean orbit removes this tension. For the Archibald solution,
$\efree=5.3\times10^{-7}$ is a factor of 4.5 below the Phinney level, and it stays below it for $|\delta g|\le3\times10^{-4}$~deg\,yr$^{-1}$
of either sign and in the prograde sensitivity range up to $7\times10^{-4}$~deg\,yr$^{-1}$ (Sec.~\ref{sec:sens}). For the
Ransom solution, $\efree=2.0\times10^{-6}$ is at or near the Phinney level (up to $2.5\times10^{-6}$ for
$\delta g=-3\times10^{-4}$~deg\,yr$^{-1}$). The maximum
apsidal misalignment allowed by the free mode, $\efree/e_{\rm forced}$, decreases from $2.2^\circ$ to $0.04$--$0.16^\circ$,
and the observed osculating misalignment of $1.94^\circ$ is periodic. Within the adopted timing covariance, the component of the
free vector perpendicular to the forced one, $e_\perp=(3.9\pm1.0)\times10^{-8}$, is formally nonzero at the $3.9\sigma$
level. Within the approximation of Eq.~\eqref{eq:geom}, $\partial e_\perp/\partial\delta g=0$: additional apsidal
precession changes only the parallel component. The perpendicular component is, however, sensitive to the direction of
the forced vector; at fixed mean inner vector, a rotation $\delta\varpi_{\rm forced}$ changes it by
$|\delta e_\perp|\simeq e_{\rm forced}|\delta\varpi_{\rm forced}|$, so the inferred $e_\perp$ corresponds to a rotation of only
$e_\perp/e_{\rm forced}=5.7\times10^{-5}$~rad $\simeq12''$ (statistical error $\simeq3''$). For comparison, the differences in
the outer argument of periastron between the propagated Archibald and the Voisin solutions (Table~\ref{tab:av}) amount
to $4.3''$--$5.4''$. If interpreted entirely as differences in the direction of the forced vector at fixed mean inner
eccentricity, they would correspond to changes of $(1.4$--$1.8)\times10^{-8}$ in $e_\perp$, comparable to its statistical
uncertainty and to 40 percent of its value. The differences in Table~\ref{tab:av} may partly reflect different
orbital-element conventions (the osculating $\omega_{\rm O}$ varies within one inner orbit by $\pm4.3''$,
Sec.~\ref{sec:compare}), but the comparison illustrates the sensitivity of $e_\perp$ to the adopted timing model. The
perpendicular component may therefore provide a useful diagnostic of the free mode, subject to systematic uncertainties in the
timing model (unmodeled long-period signals, the mapping of the elements, the direction of the forced vector, and the
change of the timing solution itself when additional precession is fitted). We do not claim a detection of the free
mode.

In terms of the mode action, $J_{\rm free}\propto\efree^2$ for a fast mode dominated by the inner orbit (with the canonical normalization $x_k=\Lambda_k^{1/2}z_k$, $\Lambda_k$ the circular angular momenta, the outer
component carries a fraction $3\times10^{-5}$ of the fast-mode action), so that
\begin{equation}
  \begin{gathered}
  \frac{J_{\rm free,new}}{J_{\rm free,old}}=\Bigl(\frac{\efree^{\rm new}}{\efree^{\rm old}}\Bigr)^2
  =\frac{1}{174}\ \ \mbox{(Ransom elements)},\\
   \frac{1}{2300}\ \ \mbox{(Archibald elements)}.
  \end{gathered}
\end{equation}
\citet{LuanGoldreich2014} derived a lower bound $Q\gtrsim10^6$ on the tidal quality factor of the inner white dwarf from
the requirement that the weaker (anti-aligned) mode, whose amplitude they took from the osculating elements, survive
tidal damping over the white-dwarf cooling age. For exponential damping, $\efree(t)=e_0\exp(-t/\tau_e)$ with $\tau_e=CQ$,
the bound scales as $Q\gtrsim t/[C\ln(e_0/\efree)]$, so that for the same initial amplitude $e_0$ and age
\begin{equation}
  \frac{Q_{\rm new}}{Q_{\rm old}}=\frac{\ln(e_0/e_{\rm old})}{\ln(e_0/e_{\rm new})} .
\end{equation}
With $e_{\rm old}=2.6\times10^{-5}$ and $e_{\rm new}=5.3\times10^{-7}$ this ratio is 0.26 for $e_0=10^{-4}$ and 0.48 for
$e_0=10^{-3}$: the bound is relaxed by a factor of 2--4, depending on the unknown initial amplitude. We therefore state
only that the smaller free eccentricity allows stronger past damping; a quantitative bound on $Q$ requires a model of
the excitation at freeze-out. Conversely, a free mode at the Phinney level is consistent with stochastic excitation at
the end of mass transfer followed by negligible damping. These conclusions assume that the published elements are
osculating Kepler elements, built with the inertial masses and used as initial conditions of 1PN dynamics with the
fitted $\Delta$ (Sec.~\ref{sec:sep}), and that unmodeled
timing signals \cite{Voisin2025} do not bias them.

\subsection{Periodic forcing and the observing baseline}
In both main systems the periodic response to the outer orbit (Eq.~\eqref{eq:dper}) is comparable to or larger than
the secular signals of interest: $2\times10^{-5}$ in PSR J0337+1715, and in PSR J0435+3233 a response concentrated at
the 2036 periastron passage. Any inference about secular modes from elements measured over a fraction of the outer
period must retain the outer phase, either through SA dynamics or through direct integration.

\subsection{Implications for tests of general relativity}
For PSR J0435+3233, $\kappa$ tests the predicted two-body 1PN advance phenomenologically.
Testing a specific alternative theory would require consistent changes to both the
three-body dynamics and the timing model. Over 20~yr the three-body 1PN changes in
the eccentricity components are at most about $1/35$ of their two-body counterparts.
In $x$ the three-body signal from the change in $\sin i_1$ alone exceeds the two-body
change. In solution B its maximum of about 8~ns is comparable to the 10~ns SA error
relative to N+1 (Table~\ref{tab:j0435}). Assessing detectability requires a full timing model.

The octupole also carries information about the masses. At fixed periods, orbital
geometry, and outer phase, Eq.~\eqref{eq:foct} and Kepler's third law give
\[
 |\lambda\bm f_{\rm oct}|\propto
 |\lambda|\,m_3|m_{\rm p}-m_{\rm c}|\,m^{-2/3}(m+m_3)^{-4/3}.
\]
After periastron the predicted precision on $\lambda$ is about 2--6\%
($1/\sigma_\lambda=16$--55, Table~\ref{tab:fisher}). If we assume $\lambda=1$,
the signal instead constrains this mass combination.

In PSR J0337+1715, the EIH dynamics include the gravitomagnetic precession of the outer
orbit due to the inner orbital angular momentum \cite{Iorio2024}, about
$3\times10^{-7}$~deg\,yr$^{-1}$. The inner 1PN advance affects both the forced
eccentricity [Eq.~\eqref{eq:ef}] and the fast-mode frequency. With
$z_1=C_-v_{1-}{\rm e}^{{\rm i}g_-t}+C_+v_{1+}{\rm e}^{{\rm i}g_+t}$ and $|C_+v_{1+}|\ll|C_-v_{1-}|$, the apsidal rate
of the mean inner orbit is $\dot\varpi_1={\rm Im}(\dot z_1/z_1)\simeq g_-$. Because the free eccentricity is $10^{-3}$ of
the forced one, the mean eccentricity vector follows the slow secular mode, and its apsidal rate
($0.022$--$0.024$~deg\,yr$^{-1}$) is close to the outer apsidal frequency, far below the two-body rate of
$0.122$~deg\,yr$^{-1}$, even though the relativistic advance substantially modifies the forced eccentricity and the
fast-mode frequency.

\subsection{Applicability to other hierarchical pulsar triples}
The higher-order corrections of Sec.~\ref{sec:origin} apply to coplanar hierarchical triples with a nearly circular
inner orbit and a small outer eccentricity, away from apsidal secular resonance [$g_{\rm Q}+\kappa g_{\rm GR}-g_->0$ and
$|\Delta g_{\rm QQ}|\ll g_{\rm Q}+\kappa g_{\rm GR}-g_-$]. Under these conditions the sign of their net effect on the forced ratio,
Eq.~\eqref{eq:drho}, is set by the relativistic apsidal rate measured relative to the outer apsidal precession:
\begin{equation}
  \frac{\Delta\rho}{\rho}<0,\ =0,\ >0\qquad\mbox{for}\qquad \kappa g_{\rm GR}-g_-<,\ =,\ >\ \frac{12}{13}\,g_{\rm Q}.
\end{equation}
Cancellation thus occurs when the relativistic and quadrupole-induced apsidal rates are comparable,
$\kappa g_{\rm GR}\simeq\frac{12}{13}g_{\rm Q}+g_-$, provided that the outer apsidal precession is sufficiently slow; a
relativistic advance exceeding the quadrupole rate is not required. In PSR J0337+1715,
$\kappa g_{\rm GR}-g_-=0.099$~deg\,yr$^{-1}<\frac{12}{13}g_{\rm Q}$, and the Q$\times$Q term dominates. Near an apsidal
secular resonance the expansion breaks down, and the dynamics there is left to future work.

In the systems examined here, the SA model with the inner 1PN advance suffices when the outer periastron is distant
($a_1/r_{\rm p}\lesssim10^{-2}$) or outside the data span; a general criterion would also depend on the mass ratios, the
duration of the periastron passage and the timing precision. For very eccentric outer orbits with a periastron passage inside the data, as in the proposed
tertiary of PSR J1618$-$3921, the SA error reaches several percent of the GR signal and direct integration is required.
DA dynamics is useful for interpreting secular evolution when the observations span several outer periods. Modeling
individual timing measurements additionally requires that the neglected periodic contributions remain below the required
precision.

\subsection{Implications for future pulsar timing and astrometric observations}\label{sec:future}
Precision timing with FAST and the Square Kilometre Array (SKA) will provide opportunities to investigate Newtonian and
relativistic interactions in hierarchical pulsar triples \cite{Shao2015}. To first order in the eccentricity, the R\"omer
delay of the inner orbit is
\begin{equation}
  \Delta_{\rm R}=x\Bigl[\sin\Phi+\frac{\epsilon_2}{2}\sin2\Phi-\frac{\epsilon_1}{2}\cos2\Phi-\frac32\epsilon_1\Bigr]+\mathcal O(xe^2),
  \label{eq:romer}
\end{equation}
where $\Phi=M_1+\omega_1$ is the mean orbital longitude measured from the ascending node and $x$ is the projected
semimajor axis in time units; the conversion from the published ascending-node epoch follows the conventions of
Appendix~\ref{app:ic}. In the following, the delay changes are evaluated at fixed $\Phi$. A change $\delta\epsilon_i$ changes the second harmonic on a scale of $x|\delta\epsilon_i|/2$, and the
orbital-phase-independent term $-\frac32x\epsilon_1$, which low-eccentricity timing models usually absorb as a constant,
becomes time dependent when the eccentricity vector evolves \cite{Susobhanan2018}; its change,
$\delta\Delta_{\rm R,0}\simeq-\frac32(x\,\delta\epsilon_1+\epsilon_1\delta x)$, has a scale of $\frac32x|\delta\epsilon_1|$ at fixed $x$. For PSR J0435+3233
($x=7.98$~lt-s, solution B), Table~\ref{tab:romer} converts the largest changes of Table~\ref{tab:j0435} into these two time
scales. They characterize the signals before the timing parameters are refitted (spin frequency and its derivatives and
the orbital elements can absorb part of them, in particular at low frequency), are not Fourier amplitudes, and the maxima
of the components need not coincide; they illustrate the hierarchy of dynamical effects relevant to precision timing:
$\mathcal O(10\,\mu{\rm s})$ for the Newtonian octupole, $\mathcal O(1\,\mu{\rm s})$ for the two-body 1PN advance and
$\mathcal O(10$--$100~{\rm ns})$ for the three-body 1PN terms, against 4--80~ns for the error of the SA model and about
$10\,\mu$s for that of the DA model. Retaining the outer orbital phase is particularly important near periastron, where the
discrepancy in $x$ (through the variation of $\sin i_1$ only) between the doubly averaged and direct models reaches
$640\,\mu$s, against 10--13~ns for the SA model.

For PSR J0435+3233 ($e_1=1.63\times10^{-4}$) the characteristic scale of the omitted second-order eccentricity terms
is $xe_1^2\simeq210$~ns. Their contribution to differences between nearby dynamical models is much smaller, of order
$xe_1|\delta e_1|$ at fixed $x$ and orbital phase: $\lesssim4$~ns for the octupole forcing and $\simeq0.01$~ns for the
three-body 1PN terms. Equation~\eqref{eq:romer} is therefore used only to estimate differential signal scales; a timing
model aiming at nanosecond accuracy must retain higher-order eccentricity terms or compute the delay directly from
the integrated coordinates.

The discrepancy between the SA-QO and full EIH models is comparable to the three-body 1PN contribution itself
(28 against 30~ns and 83 against 89~ns in Table~\ref{tab:romer}), as expected because the SA-QO model omits these
interactions. Even the averaging error relative to the N+1 model reaches about 10 percent of the three-body 1PN scales
(4 against 30~ns, 8 against 89~ns). These are ratios of maxima, not statements on post-fit precision or on the
correlation of the signal shapes. Extracting three-body relativistic interactions from future timing observations will
therefore require accurate modeling of both higher-order Newtonian dynamics and relativistic three-body effects.

\begin{table*}[!htbp]
\centering\small
\caption{PSR J0435+3233 (solution B, 20~yr): largest changes of the eccentricity components from Table~\ref{tab:j0435}
and the corresponding time scales of the second harmonic and of the orbital-phase-independent term of the R\"omer delay,
Eq.~\eqref{eq:romer}, at fixed $x=7.98$~lt-s and fixed $\Phi$, before any refit of the timing parameters.
$\max|\delta\epsilon_1|$ is the largest change of $\epsilon_1$ over the 20~yr; $\max|\delta\epsilon_i|$ is the larger of the
largest changes of $\epsilon_1$ and $\epsilon_2$.}
\label{tab:romer}
\begin{tabular}{lcccc}
\toprule
Effect & $\max|\delta\epsilon_1|$ & $\max|\delta\epsilon_i|$ & $x\max|\delta\epsilon_i|/2$ & $\frac32x\max|\delta\epsilon_1|$\\
\midrule
octupole forcing & $1.4\times10^{-6}$ & $2.8\times10^{-6}$ & $11\,\mu$s & $17\,\mu$s\\
inner two-body 1PN advance & $2.6\times10^{-7}$ & $4.2\times10^{-7}$ & $1.7\,\mu$s & $3.1\,\mu$s\\
three-body 1PN terms & $7.4\times10^{-9}$ & $7.4\times10^{-9}$ & 30~ns & 89~ns\\
SA error (N+1) & $7.0\times10^{-10}$ & $1.0\times10^{-9}$ & 4~ns & 8~ns\\
SA error (EIH) & $6.9\times10^{-9}$ & $6.9\times10^{-9}$ & 28~ns & 83~ns\\
DA error & $8.7\times10^{-7}$ & $2.3\times10^{-6}$ & $9\,\mu$s & $10\,\mu$s\\
\bottomrule
\end{tabular}
\end{table*}

\paragraph{Astrometry and spectroscopy.} The two solutions for PSR J0435+3233
already incorporate radio and $\gamma$-ray timing and Gaia astrometry \cite{Yang2026}.
They differ in mutual inclination ($85^\circ$ versus $54^\circ$) and in the
correlation of $\kappa$ and $\lambda$ ($-0.05$ versus $-0.86$ in 2030).
The tertiary mass inferred from photometry, spectroscopy, the Gaia distance, and
stellar evolutionary tracks favors B \cite{Wang2026}. In that solution an additional mass prior reduces the forecast
uncertainty in $\lambda$ by 12--17\% after periastron. Varying $P_2$, $e_2$,
$\omega_2$, and $T_{0,2}$ within the published errors changes the significances
by less than 1\% (Sec.~\ref{sec:forecast}). Independent mass and orientation
constraints are therefore particularly useful. Gaia ended science observations
on January 15, 2025 \cite{GaiaEnd2025}. Its astrometry can provide a baseline
for VLBI, optical astrometry, and spectroscopy around the 2036 passage.
\paragraph{Pulsar timing arrays.} Modeling hierarchical companions may reduce
deterministic residuals in pulsar timing array (PTA) analyses
\cite{NANOGrav2023,NANOGravGWB2023}. The outer orbital frequencies of PSR
J0337+1715 and PSR J0435+3233 are approximately 35 and 0.43~nHz. For PSR J0435+3233 the latter lies below the fundamental
frequency of 1.58~nHz for a 20-yr data span, which makes the separation of long-period orbital signatures from the spin
evolution of the pulsar particularly challenging. Modulation of the inner eccentricity vector at the outer
orbital frequency can generate sidebands at $2n_1\pm n_2$ in the second harmonic of the R\"omer delay. Their relative
amplitudes depend on the prograde and retrograde components of the eccentricity-vector motion; a purely prograde
rotation produces only the lower sideband. In addition, the
orbital-phase-independent term $-3x\epsilon_1/2$ of Eq.~\eqref{eq:romer} varies at $n_2$ and on secular time scales
\cite{Susobhanan2018}. Low-frequency timing signatures may therefore arise both from the motion of the inner barycenter
and from the evolution of the inner orbit. Their observable amplitudes depend on the observing cadence and on the
parameters absorbed by the timing fit; in a delay computed directly from integrated coordinates both are already included
and must not be added again. Quantifying their impact on PTA analyses requires simulations of pulse arrival times with
realistic sampling and correlated noise. Orbital residuals from an individual system do not by themselves generate the
inter-pulsar correlations characteristic of a gravitational-wave background.

\subsection{Scope and limitations}
\paragraph{PSR J0337+1715.} We use the published white-noise uncertainties without
rescaling for $\chi^2/N=1.35$. We fix $\delta\gamma=\delta\beta=0$ and marginalize over
$\Delta$. We used no covariance for the Ransom solution.
The coplanar approximation is adequate at the measured mutual inclination of
$1.4\times10^{-3}$~deg.

We evaluate tidal, rotational, and spin--orbit effects at fixed timing elements
(Sec.~\ref{sec:sens}). A timing refit including these effects could change both the
elements and their covariance. In addition to $-\bar{\bm e}_2\,d\rho/d\delta g$,
the response would then include $d\bar{\bm e}_1/d\delta g-\rho\,d\bar{\bm e}_2/d\delta g$.
The present sensitivity analysis omits this indirect response.

\paragraph{PSR J0435+3233.} The forecasts use orbital-element snapshots with
uncertainties based on FAST observations (Secs.~\ref{sec:nonlin} and~\ref{sec:robust}).
They assume no particular SKA configuration or sensitivity. Quantifying how much
signal a timing fit absorbs requires realistically sampled TOAs and a noise model.

\paragraph{Secular theory.} The outer-phase corrections retain first order in
$n_2^{-1}$ and the leading terms in $e_2$ for coplanar orbits away from secular resonance.

\section{Conclusions}\label{sec:concl}
The same Newtonian perturbation affects two distinct inferences from pulsar timing.
Over many outer cycles, periodic forcing can obscure a small free eccentricity.
Over part of a cycle, it can mimic relativistic precession.

\paragraph{Free eccentricity.} In PSR J0337+1715, removing periodic variations reduces
the estimate of $2.6\times10^{-5}$ to $2.0\times10^{-6}$ for the elements of
\citet{Ransom2014}. With the timing solution of \citet{Archibald2018} we obtain
$\efree=(5.3\pm0.3_{\rm stat})\times10^{-7}$. The statistical 95\% upper limit is
$5.8\times10^{-7}$ and remains at or below $6.5\times10^{-7}$ across the correlated
covariance models tested. Integrations spanning 900 and 1800~yr reproduce the local
estimate to within $10^{-8}$. The smaller amplitude allows stronger past tidal damping.

The SEP parameter has a large effect at fixed elements ($|\bm J_\Delta|=0.99$),
but the correlated shift in the fitted elements largely cancels it
($d\efree/d\Delta=-0.002$). For the reference white dwarf, additional precession
can shift $\efree$ by up to $0.9\times10^{-7}$. A synchronous polytrope reverses
the free vector while keeping its magnitude near $(4$--$5)\times10^{-7}$.
The rotation rate at which $\efree$ exceeds $10^{-6}$ depends strongly on the
white-dwarf radius (Sec.~\ref{sec:sens}).

\paragraph{Secular dynamics.} For unequal inner masses, odd multipoles can excite a
circular orbit, whereas even multipoles and the 1PN advance act at least linearly in $e_1$.
For coplanar orbits away from secular resonance, the leading quadrupole--quadrupole
and quadrupole--octupole corrections to the forced eccentricity cancel at
$\kappa g_{\rm GR}-g_-=(12/13)g_{\rm Q}$ to lowest order in $e_2$ [Eq.~\eqref{eq:drho}].
In PSR J0337+1715 their net effect is $-0.179$\% for a fixed outer orbit and
$-0.212$\% including outer precession. With higher multipoles the model reproduces
the directly fitted $\rho$ and $g_+$ to relative accuracies of about $10^{-4}$
and $3\times10^{-4}$, respectively.

\paragraph{Tests of gravity.} In PSR J0435+3233, omitting the octupole can inflate
the fitted 1PN amplitude by a factor of 2--4 in solution B. The local Gaussian
approximation predicts a larger apparent departure from GR than the significance
of the missing octupole when $|r_{\kappa\lambda}|>1/\sqrt2$.
The nonlinear fits confirm this ordering in 2030 and 2033 and its reversal in 2036.
In the noise-free 2030 forecast the two nominal significances are $3.0\sigma$ and
$1.7\sigma$, respectively. These values describe an incomplete orbital model fitted
to data generated under GR.

\paragraph{Observing strategy.} At the current precision and cadence with white
noise, both effects could reach a nominal $5\sigma$ by 2033 in either geometry.
With increased errors, reduced cadence, or annual AR(1) noise, the corresponding
epochs range from 2030.8 to 2035.3. In solution B a fixed observing budget favors
uniform coverage for the 1PN advance and concentrated coverage near the 2036
periastron for the octupole. Resolving the much smaller three-body 1PN signal
will require a timing model that retains the outer phase and accounts for the
higher-order Newtonian contributions.

\begin{acknowledgments}
This work was supported by the Research Grant of the College of Engineering, Nihon University.

\textit{AI use disclosure.}---ChatGPT 6.3 Astra (OpenAI) was used for English-language editing. Claude Opus 5.5 (Anthropic) was used to
assist with the implementation and debugging of the numerical codes and analysis scripts.
The author directed and reviewed these activities and independently verified the
numerical results through the analytic and convergence tests described in Appendix~\ref{app:checks}. The author
assumes full responsibility for the analytical derivations, the interpretation of the results, and the scientific
conclusions.
\end{acknowledgments}

\appendix
\section{Initial conditions from pulsar timing solutions}\label{app:ic}
Timing solutions give, for each orbit, $P$, $x=a\sin i/c$, $(\epsilon_1,\epsilon_2)$ and $t_{\rm asc}$. With $t_{\rm asc}$
the passage through the ascending node, the mean anomaly at time $t$ is $M=M_{\rm node}+n(t-t_{\rm asc})$, where
$M_{\rm node}$ corresponds to the true anomaly $f=-\omega$; to first order in $e$, $M=n(t-t_{\rm asc})+2e\sin\omega-\omega$.
The mean-longitude definition $t_{\rm asc}=t_p-\omega P/2\pi$ gives $M=n(t-t_{\rm asc})-\omega$. The inner state is the
Kepler state of $\bm r_1$ with total mass $m$, the outer state that of $-\bm r_2$ with total mass $m+m_3$; semimajor axes
follow from the periods by Kepler's third law. Section~\ref{sec:compare} shows that the $t_{\rm asc}$ of
\citet{Ransom2014} and \citet{Archibald2018} follow the node-passage definition.

\section{Numerical convergence and consistency checks}\label{app:checks}
\begin{itemize}
\item SA Hamiltonian: exact symbolic averaging for $l=2$--5 reproduces Eqs.~\eqref{eq:KQ}--\eqref{eq:KO}; the forcing
  Eq.~\eqref{eq:foct} agrees with the full SA equations to $\mathcal O(e_1^2)$, $\bm f_5$ to $10^{-7}$.
\item Direct integrator: two-body 1PN advance reproduced to $10^{-5}$ (N+1, EIH); outer two-body 1PN advance to
  0.5 percent (N+1+2); EIH accelerations differ from those of the three-body 1PN Lagrangian of \citet{Arakida2026} by
  $8.6\times10^{-3}$, $9.3\times10^{-7}$ and $9.3\times10^{-11}$ for $c=10$, 100 and 1000 (code units).
\item Effective LL coefficients from the numerically averaged DA Hamiltonian ($l=2,3$) reproduce the analytic ones to
  $10^{-5}$; the LL coefficients reproduce \citet{Rafikov2014} to 0.2 percent.
\item Free-eccentricity fit: window length, $c_0$ and filter dependence as in Sec.~\ref{sec:fit}--\ref{sec:sens}.
\end{itemize}
Parts of the integration and analysis codes were implemented and debugged with AI assistance (see Acknowledgments).
All results used in this paper were validated by the analytic limits and convergence tests listed above.

\section{Statistical methods}\label{app:stat}
Fisher matrices (Eq.~\eqref{eq:fisher}) were computed in scaled parameters to keep them well conditioned; Gaussian priors
were added on the diagonal (a diagonal prior covariance; see Sec.~\ref{sec:forecast} for a test with correlated priors). Nonlinear fits minimize $\chi^2=\sum_k|\mathsf C_k^{-1/2}(\bm y_k-\bm y_k^{\rm model})|^2+
\sum_i(\theta_i-\mu_i)^2/\sigma_i^2$ with a Levenberg--Marquardt algorithm, without bounds on $\kappa$ or $\lambda$. To assess the sensitivity of the restricted fits to local minima, we repeated the optimization for
2040 from 8--12 randomly selected initial points (Gaussian offsets with three times the prior standard deviations, the
remaining amplitude started in $[0,3]$). They reproduce $\sqrt{\Delta\chi^2}$ to better than 0.05 percent (120.93 for $\lambda=0$ and 12.73 for
$\kappa=0$ in solution B, 57.37 for $\lambda=0$ in solution A). The values of $\chi^2_{\min}$ for $\lambda=0$ in solution B
differ by at most 0.6 out of 14\,623; along this nearly flat valley the quadrupole-only $\hat\kappa$ varies between 3.77 and
3.89, and the six starts within 0.05 of the lowest $\chi^2$ give 3.80--3.81; we adopt the lowest-$\chi^2$ value, 3.81.
Repeating the test for solution B in 2036 and 2043 and solution A in 2043 (6--8 starts) gives $\sqrt{\Delta\chi^2}$ to
0.02 percent and $\hat\kappa$ within 2.31--2.33, 3.81--3.87 and $-0.97$ to $-0.96$, consistent with the values of
Sec.~\ref{sec:forecast}. The rejection of the quadrupole-only model is therefore robust, although the inferred value of
$\kappa$ within that model is less tightly determined. Noise-free (Asimov) data with prior means at the
true values give $\chi^2_{\min}=0$ for the true model, so that $\Delta\chi^2$ equals $\chi^2_{\min}$ under the null; noisy
realizations draw both the data and the prior means. The free-eccentricity uncertainty is propagated linearly,
$\mathsf C_{\rm free}=\mathsf J_{\rm free}\mathsf C_\theta\mathsf J_{\rm free}^{\rm T}$, and sampled from the resulting
bivariate normal distribution of $\bm e_{\rm free}$; $\mathsf C_\theta$ is computed from the published derivatives as in Appendix~\ref{app:cov}.
\section{Covariance of the Archibald solution: published derivatives and reconstruction}\label{app:cov}
The public release of \citet{Archibald2018code} contains the timing code, 21\,009 TOAs of 2012--2014
(MJD~55957--56878) with their uncertainties, and analysis notebooks with the output of the derivative refit (marginal
errors only). The derivative package referenced by the notebooks is not part of that release; the per-TOA derivatives are
provided by the data record \cite{Archibald2018data}, which we use for the adopted covariance (Sec.~\ref{sec:cov}).
The reconstruction below was made before the data record was available and serves as an independent check. It uses
a design matrix from an independent implementation of the timing model in the 15 orbital parameters ($x_{1,2}$,
$x_{1,2}\cot i_{1,2}$, $P_{1,2}$, $\epsilon_{1,2}$ of both orbits, $t_{\rm asc,1,2}$, $q_1=m_{\rm c}/m_{\rm p}$, $\delta\Omega$,
$\Delta$), with masses from Kepler's third law (reproducing the published values to $10^{-4}$), Newtonian dynamics with
the SEP terms, and the R\"omer, Einstein and Shapiro delays; the Einstein delay supplies most of the information on the
inclinations. The 21\,009 real TOAs are extended to MJD~57865 by repeating the sampling and errors of MJD~56500--56878
(38\,579 TOAs). Derivatives are central differences (steps of 10 published standard deviations; 3 change them by
$\le4\times10^{-4}$), and nine linear nuisance terms (phase, $t$, $t^2$, annual and semi-annual terms, and annual terms times
$t$) stand in for spin, astrometry and dispersion measure; other nuisance bases change $\sigma(\efree)$ by $\le4$ percent.
The covariance $\mathsf C_\theta=(F_{\theta\theta}-F_{\theta\eta}F_{\eta\eta}^{-1}F_{\eta\theta})^{-1}$, with $\bm\eta$ the
nuisance parameters and $\mathsf W={\rm diag}(\sigma_k^{-2})$, is scaled by one calibration factor for the standard
deviations, $f_{\rm cal}=1.44$ (the median ratio of published to model errors; $\mathsf C_{\rm calibrated}=f_{\rm cal}^2\mathsf
C_{\rm model}$). The model then reproduces the published marginal errors to within 0.87--1.15 for 10 of the 15 parameters
and overestimates those of $x\cot i$, $q$ and $\delta\Omega$ by factors of 1.5--2.3. We use the calibrated model covariance and,
alternatively, the published marginal errors combined with the model correlations.

\paragraph{Comparison with the published derivatives.} The CSV file of the data record lists, for 27\,110 TOAs
(MJD~55957--57867), the residual, its uncertainty (in phase) and the derivatives with respect to the 40 fitted
parameters. $\mathsf C=(\mathsf D^{\rm T}\mathsf W\mathsf D)^{-1}$ from these columns reproduces the uncertainties of the
derivative refit in the public notebooks to 0.982--0.999 for the 15 orbital parameters and to 1.007 and 1.011 for
$\delta\gamma$ and $\delta\beta$, so the file contains the information of the published fit. The reconstruction
reproduces the published correlations with a median absolute difference of 0.03 and the key correlation
$r_{\epsilon_{1,1},\Delta}$ to 0.006 ($-0.993$ against $-0.9986$ with $\delta\gamma=\delta\beta=0$). The largest
differences involve $\epsilon_{2,1}$ (e.g.\ $r_{\epsilon_{1,1},\epsilon_{2,1}}=-0.45$ against $-0.79$) and the pair
$q_1$--$\delta\Omega$, which have little influence on $\efree$. The resulting $\sigma(\efree)$ is $(3.5$--$7.5)\times10^{-8}$ for the reconstruction variants, against
$3.1\times10^{-8}$ (adopted) and $7.3\times10^{-8}$ (PPN-marginalized) from the published derivatives; the adopted value lies
just below the reconstructed range. With a near-degenerate pair the residual variance along $\bm e_{\rm free}$ scales as
$1-r^2$: $r_{\epsilon_{1,1},\Delta}=-0.993$ and $-0.9986$ give $\sqrt{1-r^2}=0.12$ and $0.053$, so a difference of 0.006 in the
correlation changes the canceled error of $\epsilon_{1,1}$ by a factor of 2. A reconstruction can therefore reproduce the
degeneracy but not its exact depth, which requires the published derivatives.

\section{Analytic quadrupole--octupole correction}\label{app:qo}
For coplanar orbits we use the complex eccentricity $z=e_x+{\rm i}e_y$ in the frame of the outer orbit (outer periapse on
the real axis), the outer mean anomaly $L=n_2t$ and true anomaly $F$. With $\jh=\hat{\bm z}$, Eqs.~\eqref{eq:foct} and
\eqref{eq:lin} become
\begin{equation}
  \begin{gathered}
  \dot z=\mathcal A z+f_{\rm oct},\\
   \mathcal Az={\rm i}q\Bigl(\frac{a_2}{r_2}\Bigr)^3\bigl[z+5{\rm e}^{2{\rm i}F}z^*\bigr],\\
   f_{\rm oct}={\rm i}f\Bigl(\frac{a_2}{r_2}\Bigr)^4{\rm e}^{{\rm i}F},
  \end{gathered}
\end{equation}
with $q=\frac34n_1(m_3/m)(a_1/a_2)^3$ and $f=\frac{15}{16}n_1(m_3/m)\,d\,(a_1/a_2)^4$ (the 1PN term adds ${\rm i}\kappa g_{\rm GR}z$
and does not contribute to the corrections). To first order in $e_2$, $a_2/r_2=1+e_2\cos L$ and $F=L+2e_2\sin L$, so that
\begin{equation}
  \begin{gathered}
  f_{\rm oct}={\rm i}f\bigl[{\rm e}^{{\rm i}L}+e_2\bigl(1+3{\rm e}^{2{\rm i}L}\bigr)\bigr]+\mathcal O(e_2^2),\\
  f_0={\rm i}fe_2,\\
   u=\frac{f}{n_2}\Bigl[{\rm e}^{{\rm i}L}+\frac32e_2{\rm e}^{2{\rm i}L}\Bigr],
  \end{gathered}
\end{equation}
where $u$ is the zero-mean solution of $\dot u=\tilde f$. Inserting $u$ in $\mathcal A$ and averaging over $L$ gives,
to lowest order in $e_2$,
\begin{equation}
  \begin{gathered}
  \Delta f=\langle\widetilde{\mathcal A}u\rangle
  ={\rm i}\,\frac{qf}{n_2}e_2\Bigl[\frac32+5\Bigl(-\frac12+\frac32\Bigr)\Bigr]
  ={\rm i}\,\frac{13}{2}\frac{qf}{n_2}e_2,\\
  \frac{\Delta f}{f_0}=\frac{13}{2}\frac{q}{n_2}.
  \end{gathered}
\end{equation}
The first term, $\frac32$, comes from the $z$ part of $\mathcal A$ through the periodic factor $3e_2\cos L$ of
$(a_2/r_2)^3$ acting on the ${\rm e}^{{\rm i}L}$ term of $u$; in the $z^*$ part, ${\rm e}^{2{\rm i}F}(a_2/r_2)^3u^*$ contributes
$-\frac12$ from the $e_2$ terms of ${\rm e}^{2{\rm i}F}(a_2/r_2)^3$ acting on ${\rm e}^{-{\rm i}L}$ and $+\frac32$ from the
${\rm e}^{-2{\rm i}L}$ term of $u^*$.
In the same way, $\mathsf U z=(5q/2n_2){\rm e}^{2{\rm i}L}z^*$ at $e_2\to0$ gives
$\langle\widetilde{\mathcal A}\mathsf Uz\rangle={\rm i}(25q^2/2n_2)z$, i.e.\ Eq.~\eqref{eq:brown}. For a fixed outer orbit the forced solution of $\dot z={\rm i}(g_{\rm Q}+\kappa g_{\rm GR})z+f_0$ is
$z_{\rm forced}={\rm i}f_0/(g_{\rm Q}+\kappa g_{\rm GR})=-fe_2/(g_{\rm Q}+\kappa g_{\rm GR})$, with magnitude
$e_{\rm forced}=|f_0|/(g_{\rm Q}+\kappa g_{\rm GR})$, or $|f_0|/(A_{11}-g_-)$ in the frame of the precessing outer apse;
together with $\Delta f$ and $\Delta g$ these give Eqs.~\eqref{eq:qo} and \eqref{eq:drho} ($q=g_{\rm Q}$ to this order). The averages were
verified with computer algebra (script \texttt{qo\_analytic.py} of the code package).

\section*{Data availability}
All scripts that reproduce the numbers, tables and figures of this paper (Python; MIT license) are provided as a code
package and will be deposited in a public repository (Zenodo) upon publication. The EIH check of
Appendix~\ref{app:checks} uses the code release of \citet{Arakida2026} (doi:10.5281/zenodo.25214956). The adopted
covariance uses the per-TOA residuals and derivatives of the data record of \citet{Archibald2018data}
(doi:10.5281/zenodo.1241122); the reconstruction of Appendix~\ref{app:cov} uses the TOAs and notebook outputs of the code
release of \citet{Archibald2018code}.

%

\end{document}